\documentclass[11pt]{article}

\usepackage[margin=1in]{geometry}
\usepackage{amsmath, amssymb, amsthm, mathtools}
\usepackage{bm}
\IfFileExists{bbm.sty}{\usepackage{bbm}}{}
\IfFileExists{algorithm.sty}{\usepackage{algorithm}}{}
\usepackage{float}
\IfFileExists{algorithmic.sty}{\usepackage{algorithmic}}{}
\usepackage{enumitem}
\usepackage{natbib}
\usepackage{graphicx,xcolor}
\usepackage{hyperref}
\usepackage{bbm}

\hypersetup{
    pdftitle={Residual-Based Tests of Conditional Independence for Random Objects},
    colorlinks=true,
    linkcolor=blue,
    citecolor=blue,
    urlcolor=blue
}

\newtheorem{theorem}{Theorem}
\newtheorem{assumption}{Assumption}

\newtheorem{proposition}{Proposition}
\newtheorem{corollary}{Corollary}
\theoremstyle{definition}

\newcommand{\calX}{\mathcal X}
\newcommand{\calY}{\mathcal Y}
\newcommand{\calZ}{\mathcal Z}
\newcommand{\calB}{\mathcal B}

\newcommand{\calF}{\mathcal F}

\providecommand{\mathbbm}[1]{\mathbf{#1}}

\newcommand{\indep}{\perp\!\!\!\perp}

\def\P{\mathbb P}
\def\E{\mathbb E}

\title{
Residual-Based Tests of Conditional Independence \\
for Random Objects
}

\author{
Baiyu Chen$^{\mathrm{a}}$, Chao Ying$^{\mathrm{b}}$, Zhou Yu$^{\mathrm{c}}$\\[0.8em]
\small $^{\mathrm{a}}$Faculty of Business for Science and Technology, School of Management,\\
\small University of Science and Technology of China\\[0.4em]
\small $^{\mathrm{b}}$Department of Data Science and Artificial Intelligence,\\
\small The Hong Kong Polytechnic University\\[0.4em]
\small $^{\mathrm{c}}$School of Statistics, East China Normal University
}

\date{}

\begin{document}
\maketitle

\begin{abstract}
We develop two residual-based tests of conditional independence for random objects $X$, $Y$ and $Z$ taking values in possibly different metric spaces. We construct a global test and a maximum test from products of conditionally centered indicators of membership in metric balls. The global test sums products of scores from observations with nearby conditioning values, accumulating evidence across regions and pairs of balls. The maximum test takes the largest absolute standardized mean score over pairs of balls and regions of the conditioning space. For balls sampled independently of the testing sample, we establish uniform asymptotic size control for the global test by multiplier bootstrap. Under the stated regularity conditions, the global test attains the minimax detection rate $n^{-2\alpha/(4\alpha+d)}$ for the root mean square of the conditional covariances between ball indicators. Here $\alpha$ is the H\"older smoothness of the conditional probabilities in $Z$, and balls of small radius $h$ in the conditioning space have probability of order $h^d$. The maximum test controls size asymptotically and has power tending to one when absolute mean score for even one pair of balls in one region dominates the simultaneous estimation error. Simulation studies and applications to flower photographs and brain diffusion tensors illustrate the validity of the proposed test.
\end{abstract}


\section{Introduction}
We study the problem of testing whether $X$ and $Y$ are conditionally independent given $Z$ when all three variables can take values in possibly different metric spaces. In electroencephalography, investigators test whether trajectories from two groups of electrodes are conditionally independent given the recordings from the other group \citep{Lundborg2022}. In studies of peptide conformation, two backbone dihedral angles can be examined for dependence given the other pbserved angles, so that the conditioning variables takes values on a torus \citep{GottardPanzera2024}. In single-cell studies, each donor contributes a gene expression distribution for each immune cell type, and the question is whether the distributions for two types remain dependent given those for the other types \citep{WenNiZhu2026}. 

For marginal independence, there is an extensive literature on methods that use the geometry of the observation spaces. Distance covariance characterizes independence for Euclidean random vectors with finite first moments and extends to metric spaces of strong negative type \citep{SzekelyRizzoBakirov2007,Lyons2013}. Kernel methods characterize dependence through covariances between functions of the two variables in reproducing kernel Hilbert spaces \citep{GrettonBousquetSmolaScholkopf2005}. Kernels induced by distances of negative type give an explicit link between the preceding two approaches \citep{Sejdinovic2013}. A third approach compares probabilities assigned to neighborhoods of the observed objects. This idea underlies ball covariance \citep{Pan2020Ball} and the use of metric distribution functions for testing mutual independence \citep{Wang2024MDF}. The distance profile of an object, as defined by \citet{DubeyChenMuller2024}, describes how much probability is contained in a ball around that object as the radius increases. \citet{ChenDubey2026} use joint distance profiles to construct tests of mutual independence and establish minimax optimality for the marginal testing problem they study. 

Conditioning changes the statistical problem in two respects. First, the conditional distributions of $X$ and $Y$ can both vary with $Z$ even under conditional independence. Pooling observations with nearby $Z$ values without accounting for this variation can create spurious evidence of conditional dependence and inflate the type I error. Second, genuine dependence can itself change with $Z$. An excess probability of joint occurrence of $X$ and $Y$ in one part of the conditioning space may be offset by a deficit elsewhere. A test must therefore account for changes in each conditional margin while retaining evidence of dependence that varies over the support of $Z$. 

For random vectors, one approach to testing conditional independence is to compare the laws of \(X\mid (Y,Z)\) with \(X\mid Z\). \citet{SuWhite2008} compare them using a weighted Hellinger distance, while \citet{Banerjee2026} use ball divergence. Regression-based tests examine covariances between residuals \citep{ShahPeters2020}, weight those covariances to detect changes of sign across $Z$ \citep{Scheidegger2022}, or use inner products of residuals for Hilbert-space-valued observations \citep{Lundborg2022}. Other approaches quantify conditional dependence through conditional distance correlation \citep{Wang2015CdCor} or kernel conditional covariance operators \citep{Fukumizu2007,ZhangKCI2011}, with connections between the two developed by \citet{Sheng2023}. For random elements in general topological spaces, \citet{HuangDebSen2022} use kernels and geometric graphs to estimate a kernel partial correlation coefficient. After constructing the test statistc, a related question is how to obtain critical values under the null when the distribution of \(X\) may vary with \(Z\). \citet{Berrett2020CPT} weight permutations according to the conditional law of \(X\mid Z\), while \citet{Kim2022Local} restrict permutations to groups of observations with similar \(Z\)-values.

Several recent papers study conditional independence for random objects in metric spaces. \citet{ZhouMuller2026} develop a test based on distance profiles. At each value of $Z$, they compare the joint distance profile of $X$ and $Y$ with the product of their marginal distance profiles. The resulting conditional profile association describes how the strength of dependence varies with $Z$. Their estimation and testing theory focuses on a continuous real-valued $Z$. Two susequent papers allow all three variables to take values in different metric spaces. \citet{TanLiXue2026} represent each object $X$ by its distance function $d_X(\cdot,X)$ and then perform conditional independent test for Hilbertian random elements by kernel methods. For metric spaces of negative type, \citet{ZhangYangShao2026} map each object $X$ to a random element $\Phi_X(X)$ in a Hilbert space, allowing the authors to test the equivalent hypothesis in Hilbert spaces. In practice, they fit generatives models for the conditional distributions.

In this paper, we develop a residual-based global test that combines conditional adjustment with the accumulation of local evidence. Let $\theta$ index the centers and radii of a pair of metric balls $G_\theta$ and $H_\theta$ in the space of $X$ and $Y$, and define
\begin{equation*}
      \gamma_\theta(z)=P(X\in G_\theta,Y\in H_\theta \mid Z=z)-P(X\in G_\theta\mid Z=z)P(Y\in H_\theta\mid Z=z).
\end{equation*}
The motivation is straightforward. The covariance $\gamma_\theta$ vanishes under every $\theta$ for almost every $z$. So if the profile $\Theta$ consisting of $\theta$'s is rich enough, accumulating signals $\gamma_\theta^2$ all over $\Theta$ and the $Z$ space is sufficient to test the conditional dependence. The same probability discrepancy underlies the conditional profile association of \citet{ZhouMuller2026}. They estimate the joint and marginal conditional probabilities in $\gamma_\theta(z)$ by local linear regression before squaring and integrating the estimated discrepancy. But we propose a two-step procedure that circumvents the need to estimate $\gamma_\theta(z)$ pointwise. We expoit the fact that 
\begin{equation*}
\gamma_\theta(z)=E \big[\{\mathbbm1(X\in G_\theta)-m_\theta(z)\}\{\mathbbm1(Y\in H_\theta)-n_\theta(z)\}\mid Z=z\big]
\end{equation*} 
where $m_\theta(z)=E\{\mathbbm1(X\in G_\theta)\mid Z=z\}$ is the conditional probability. First, we estimate $m_\theta(z)$, $n_\theta(z)$ by cross-fitted $k$-nearest-neighbor regression on $Z$ and form the multiplied residual scores. Second, we aggregate products of residual scores over distinct observations whose $Z$-values are within distance $h$. With the true conditional means, each such product has conditional expectation $\gamma_\theta(Z_i)\gamma_\theta(Z_j)$ which approximates $\gamma_\theta(Z_i)^2$ without introducing the variance term that would arise from squaring an individual score. 

Compared with \citet{ZhouMuller2026}, this construction offers several advantages. First, the residual formulation allows us to dispense with the estimation of joint conditional profiles and reduces the regression problems to estimating the conditional means of binary responses. Second, separating the $k$NN regression and pairing steps allows us to detect dependence at a much finer spatial scale that is required for reliable regression estimation. Suppose that a ball of radius $h$ in the conditioning space has probability of order $h^d$, where $d$ characterizes the local dimension of the distribution of $Z$. Our theory accommodates $nh^d\rightarrow0$ and $n^2h^d/(\log n)^2\rightarrow\infty$, a regime in which the expected number of neighbors per observation vanishes while the total number of nearby pairs diverges. By contrast, \citet{ZhouMuller2026} requires the expected number of observations in each smoothing neighborhood diverges. Lastly, both the nearest-neighbor regression and the pairing of observations rely solely on distances in the conditioning space. This enables us to permit $Z$ in a general metric space, extending the scope of the profile association of \citet{ZhouMuller2026}.

Both \citet{TanLiXue2026} and \citet{ZhangYangShao2026} also accommodate a metric-space-valued $Z$ and share a common strategy of mapping the random objects into Hilbert spaces and testing conditional independence therein. Our method operates directly in the original metric spaces, skipping the embeddings and subsequent estimation of cross-covariance operators or conditional generative models and providing a more intuitive constrcution with an interpretation in terms of conditional covariances between ball indicators.

Our theoretical contribution is to establish uniform validity and minimax optimality for the global test. For conditional independence testing, \citet{ZhouMuller2026} derive asymptotic null results, while \citet{TanLiXue2026} and \citet{ZhangYangShao2026} also provide local power guarantees. We further characterize the fundamental detection limit over a class of distributions with $\alpha$-H\"older continuous conditional probabilities. Under the stated regularity conditions, we establish uniform asymptotic size control for the multiplier bootstrap test and show that it detects alternatives at the minimax separation rate $n^{-2\alpha/(4\alpha+d)}$, measured by $\{\int_\Theta E[\gamma_\theta(Z)^2]\,\nu(d\theta)\}^{1/2}$. The power guarantee holds uniformly over alternatives exceeding a sufficiently large constant multiple of this rate. We also prove that no test with controlled size can achieve a faster rate uniformly over the model class. Our test attains this limit with estimated conditional means, showing that the $k$NN regression step preserves the optimal detection rate.

Finally, averaging over locations and profiles favors weak but widespread conditional dependence. Dependence confined to a small region of the conditioning space can be substantial there and still make a small contribution to the overall mean square discrepancy. So we supplement the global test with another newly proposed maximum test that targets this situation by comparing the largest absolute standardized local mean scores. We establish asymptotic size control and power tending to one when one local departure is sufficiently strong. The two tests can be combined when the form of dependence is unknown. 

The rest of the paper is organized as follows. Sections~\ref{sec:global-method} and~\ref{sec:global-theory} present the global test and its detection theory, and Section~\ref{subsec:max-validity} develops the maximum test and its power against localized alternatives. Extensive simulation studies are provided in Section~\ref{simu}, and applications to the flower photograph dataset and brain diffusion tensor dataset are in Section~\ref{real}. A discussion in Section~\ref{sec:discussion} concludes this paper. All proofs of theoretical results can be found in the Supplement.

\section{Construction of the global test}
\label{sec:global-method}
Let $(\Omega,\calF,\mathsf{P})$ be a probability space and let $\calX$ be a complete separable metric space equipped with a metric $d_X(\cdot,\cdot)$. Let $\calB(\calX)$ be the Borel $\sigma$-field generated by open sets in $\calX$. Let $X:\Omega\rightarrow\calX$ be a random element measurable w.r.t. $\calF/\calB(\calX)$. Here $X$ is usually called a random object in $(\calX,d_X)$. Similar definitions can be made for random objects $Y\in (\calY,d_Y)$ and $Z\in(\calZ,d_Z)$. Then $(X,Y):\Omega\rightarrow\calB(\calX)\times\calB(\calY)$ is measurable w.r.t. $\calF/(\calB(\calX)\times\calB(\calY))$, where $\calB(\calX)\times\calB(\calY)$ is the product $\sigma$-field. Let $P_X=\mathsf{P}\circ X^{-1}$, $P_{X,Y}=\mathsf{P}\circ (X,Y)^{-1}$ and $P=\mathsf{P}\circ (X,Y,Z)^{-1}$ be the distributions of $X$, $(X,Y)$, and $(X,Y,Z)$ respectively. Let $P_{X\mid Z}$ be the conditional distribution of $X$ given $Z$. 

\subsection{Three population measures of conditional dependence}

For random objects $X,Y,Z$ taking values in complete separable metric spaces $(\mathcal X,d_X)$, $(\mathcal Y,d_Y)$, and $(\mathcal Z,d_Z)$, equipped with their Borel $\sigma$-fields, we test
\[
 H_0:X\perp\!\!\!\perp Y\mid Z,
 \quad\text{i.e.,}\quad
 P_{X,Y\mid Z=z}=P_{X\mid Z=z}\otimes P_{Y\mid Z=z}
 \quad\text{for }P_Z\text{-almost every }z.
\]
Metric balls provide a way to examine distributions of random objects without choosing vector coordinates. For example, $\P\{d_X(X,u)\le r\mid Z=z\}$ is the conditional probability that $X$
falls within radius $r$ of a center $u$. As $r$ varies, these probabilities form a conditional distance profile, following the idea of \citet{DubeyChenMuller2024}. Under conditional independence, the probability that $X$ and $Y$ fall in two specified balls must equal the product of their individual probabilities, given the same value of $Z$. Our test looks for violations of these equalities across different centers, radii, and conditioning values.

We first describe this construction for general measurable sets $G\subseteq\mathcal X$ and $H\subseteq\mathcal Y$. Define
\[
 \begin{aligned}
 A_G(x)&=\mathbbm1(x\in G),&
 m_G(z)&=\E\{A_G(X)\mid Z=z\},\\
  B_H(y)&=\mathbbm1(y\in H),&
 n_H(z)&=\E\{B_H(Y)\mid Z=z\}.
 \end{aligned}
\]
The conditional covariance of the two indicators is
\begin{equation}
 \begin{split}
 \gamma_{G,H}(z)
 &=\E[\{A_G(X)-m_G(Z)\}\{B_H(Y)-n_H(Z)\}\mid Z=z]\\
 &=\P(X\in G,Y\in H\mid Z=z)
       -\P(X\in G\mid Z=z)\P(Y\in H\mid Z=z).
 \end{split}
 \label{eq:generic-profile-covariance}
\end{equation}
Under $H_0$, this covariance is zero for every pair $(G,H)$ and for $P_Z$-almost every $z$. To obtain a converse, the chosen sets must be rich enough to determine the conditional distributions.

Let $\mathcal G_X$ and $\mathcal G_Y$ be countable collections of measurable sets such that $\mathcal X\in\mathcal G_X$, $\mathcal Y\in\mathcal G_Y$, and each collection is closed under finite intersections. Such a collection is called a $\pi$-system. Assume also that $\sigma(\mathcal G_X)=\mathcal B(\mathcal X)$ and $\sigma(\mathcal G_Y)=\mathcal B(\mathcal Y)$. These collections exist: for $\mathcal G_X$, take all finite intersections of open balls with centers in a countable dense subset of $\mathcal X$ and positive rational radii, and include $\mathcal X$ itself as one additional set. For weights $w_{G,H}>0$ satisfying $\sum_{G\in\mathcal G_X}\sum_{H\in\mathcal G_Y}w_{G,H}=1$, define
\begin{equation}
 \mathcal T_{\mathrm{0}}
   =\sum_{G\in\mathcal G_X}\sum_{H\in\mathcal G_Y}
        w_{G,H}E\{\gamma_{G,H}(Z)^2\}.
 \label{eq:determining-target}
\end{equation}

\begin{proposition}
\label{prop:identification-rigorous}
For $\mathcal G_X$ and $\mathcal G_Y$ satisfying the conditions above,
$\mathcal T_{\mathrm{0}}=0$ if and only if
$X\perp\!\!\!\perp Y\mid Z$.
\end{proposition}

Every term in \(\mathcal T_{\mathrm{0}}\) is nonnegative and every weight is positive. Hence \(\mathcal T_{\mathrm{0}}=0\) forces all the included conditional covariances to vanish. Countability allows these equalities to hold simultaneously outside one \(P_Z\)-null set. The assumptions \(\sigma(\mathcal G_X)=\mathcal B(\mathcal X)\) and \(\sigma(\mathcal G_Y)=\mathcal B(\mathcal Y)\) mean that every Borel set can be obtained from the corresponding collection using complements and countable unions. Since these collections are also closed under finite intersections, the \(\pi\)-\(\lambda\) theorem extends the equalities to all measurable sets \citep{Kallenberg2021}. Squaring the covariances prevents positive and negative values from canceling in the average.

For the statistic used in this paper, we choose metric balls as the measurable sets. A profile $\theta=(u,v,r,s)$ belonging to $\Theta=\mathcal X\times\mathcal Y\times\mathbb R^+\times\mathbb R^+$ specifies the two balls
\[
 G_{u,r}=\{x:d_X(x,u)\le r\},\quad
 H_{v,s}=\{y:d_Y(y,v)\le s\},\quad r,s>0.
\]
Their indicator functions are
\[
 A_\theta(x)=\mathbbm1\{d_X(x,u)\le r\},\quad
 B_\theta(y)=\mathbbm1\{d_Y(y,v)\le s\}.
\]
Write $m_\theta=m_{G_{u,r}}$, $n_\theta=n_{H_{v,s}}$, and $\gamma_\theta=\gamma_{G_{u,r},H_{v,s}}$. Different centers and radii examine different regions of $\mathcal X$ and $\mathcal Y$. Fix a probability measure $\nu$ on $\Theta$ and define
\begin{equation}
 \mathcal T=\int_\Theta \E\{\gamma_\theta(Z)^2\}\,d\nu(\theta).
 \label{eq:continuum-ball-target}
\end{equation}
The collection of all metric balls need not be a $\pi$-system: the intersection of two balls may not be a ball. Proposition~\ref{prop:identification-rigorous} therefore does not by itself establish identification for this choice of profiles. The following proposition gives sufficient conditions.

\begin{proposition}
\label{prop:continuum-identification}
Suppose that:
\begin{enumerate}
\item[(i)] $\nu$ has full support on $\Theta$;
\item[(ii)] the conditional covariances can be chosen to be jointly measurable in $(\theta,z)$, with $\theta\mapsto\gamma_\theta(z)$ continuous for every $z$ in a set of $P_Z$-probability one;
\item[(iii)] the ball rectangles $G_{u,r}\times H_{v,s}$ determine probability measures on $\mathcal X\times\mathcal Y$: two probability measures agreeing on all these rectangles are equal.
\end{enumerate}
Then $\mathcal T=0$ if and only if $X\perp\!\!\!\perp Y\mid Z$.
\end{proposition}

Condition (i) assigns positive probability to every nonempty open set of centers and radii. Under condition (ii), a nonzero value of $\gamma_\theta(z)$ remains nonzero for nearby profiles. For each such $z$, this gives $\int_\Theta\gamma_\theta(z)^2\,d\nu(\theta)>0$ even if the particular profile at which it was first found has zero probability under $\nu$. Averaging over $Z$ therefore detects nonzero conditional covariances that occur on a set of positive $P_Z$-probability. Condition (iii) ensures that vanishing covariances for all ball profiles imply equality of the conditional joint distribution and the product of its marginals. 

The integral in \eqref{eq:continuum-ball-target} involves all centers and radii and cannot be evaluated directly from a finite sample. We therefore use a collection $\Theta_n=\{\theta_1,...,\theta_{M_n}\}$ of $M_n$ profiles and hold these selected profiles fixed when taking expectations over the observations. If a profile is sampled more than once, each occurrence is counted in sums over $\Theta_n$. The corresponding finite target is
\begin{equation}
 \mathcal T_{M,n}
    =\frac1{M_n}\sum_{\theta\in\Theta_n}\E\{\gamma_\theta(Z)^2\}.
 \label{eq:finite-profile-target}
\end{equation}
Here each expectation averages over $Z$. A finite collection can miss dependence that other profiles would reveal. To relate $\mathcal T_{M,n}$ to $\mathcal T$, the theory uses independent draws from $\nu$, sampled independently of the observations used for testing; see Assumption~\ref{asmp:global-construction}(i). Theorem~\ref{thm:uniform-global-upper} specifies how $M_n$ must grow to detect departures measured by $\mathcal T$.

\subsection{Estimating conditional probabilities}

Let $O_i=(X_i,Y_i,Z_i)$, $1\le i\le n$, be independent observations from $P$, independent of $\Theta_n$. Write $A_{\theta i}=A_\theta(X_i)$ and $B_{\theta i}=B_\theta(Y_i)$. To estimate $\gamma_\theta(z)$, a natural first attempt is to calculate the covariance of these two indicators among observations whose $Z$-values lie in a small neighborhood $C$ of $z$. However, both
conditional means may change as $Z$ varies within $C$, creating covariance even under conditional independence. Indeed,
\[
 \operatorname{Cov}\{A_\theta(X),B_\theta(Y)\mid Z\in C\}
 =E\{\gamma_\theta(Z)\mid Z\in C\}
   +\operatorname{Cov}\{m_\theta(Z),n_\theta(Z)\mid Z\in C\}.
\]
Under $H_0$, the first term is zero, but the second need not be. For example, let $Z$ be uniform on $[0,1]$, and let $A$ and $B$, given $Z=z$, be independent Bernoulli variables with success probability $z$. For any nondegenerate interval $C\subseteq[0,1]$, $\operatorname{Cov}(A,B\mid Z\in C)=\operatorname{Var}(Z\mid Z\in C)>0$. Thus the covariance within $C$ includes dependence caused by variation in the conditional means.

We remove this contribution by substracting the conditional mean at each observation's own value of $Z$. Define the residual score
\[
 \eta_{\theta i}
   =\{A_{\theta i}-m_\theta(Z_i)\}
      \{B_{\theta i}-n_\theta(Z_i)\}.
\]
Then $\E(\eta_{\theta i}\mid Z_i)=\gamma_\theta(Z_i)$. In particular, $E(\eta_{\theta i}\mid Z_i)=0$ under $H_0$, even when $m_\theta$ and $n_\theta$ vary substantially with $Z$. We refer to this subtraction at each $Z_i$ as pointwise residualization. The remaining task is to estimate $m_\theta(Z_i)$ and $n_\theta(Z_i)$ accurately enough.

We estimate the two conditional probabilities by nearest-neighbor regression of the ball indicators on $Z$ \citep{Stone1977,Kpotufe2011}, using separate observations to fit the probabilities and evaluate the scores. Divide the sample into a fixed number $K$ of folds
$\mathcal I_1,\ldots,\mathcal I_K$, chosen independently of the data, and write $N_q=|\mathcal I_q|$. For observations in $\mathcal I_q$, fit the conditional probabilities using only
$\mathcal D_{-q}=\{O_\ell:\ell\notin\mathcal I_q\}$. Let $\mathcal N_{k_n}^{(-q)}(z)$ contain the indices of the $k_n$ nearest training $Z$-values to $z$, with a fixed rule for breaking ties. Set
 \[
 \widehat m_\theta^{(-q)}(z)
   =\frac1{k_n}\sum_{\ell\in\mathcal N_{k_n}^{(-q)}(z)}A_{\theta\ell},\quad
\widehat n_\theta^{(-q)}(z)
   =\frac1{k_n}\sum_{\ell\in\mathcal N_{k_n}^{(-q)}(z)}B_{\theta\ell}.
\]
Thus $\widehat m_\theta^{(-q)}(Z_i)$ is the proportion of nearby training observations whose $X$-values lie in the profile ball $G_{u,r}$;  $\widehat n_\theta^{(-q)}(Z_i)$ is defined in the same way for $Y$. For $i\in\mathcal I_q$, form
\[
 \widehat\eta_{\theta i}
  =\{A_{\theta i}-\widehat m_\theta^{(-q)}(Z_i)\}
     \{B_{\theta i}-\widehat n_\theta^{(-q)}(Z_i)\}.
\]
Observation $i$ contributes its indicators to this score, but is excluded from the sample used to estimate the two probabilities that are subtracted. This separation is called cross-fitting. Holding the profiles and folds fixed, independence of observation $i$ and $\mathcal D_{-q}$ gives
\[
 \begin{split}
 E(\widehat\eta_{\theta i}\mid Z_i=z,\mathcal D_{-q})
  ={}\gamma_\theta(z)+\{\widehat m_\theta^{(-q)}(z)-m_\theta(z)\}
       \{\widehat n_\theta^{(-q)}(z)-n_\theta(z)\}.
 \end{split}
\]
If both estimation errors at $z$ are at most $\varepsilon$, the error in the conditional mean of the score is at most $\varepsilon^2$. There is no term involving either estimation error alone. This property, often called orthogonality, reduces the accuracy required of the conditional probability estimates \citep{ChernozhukovEtAl2018}.

\subsection{The global statistic and its bootstrap}\label{bootstrap}
To estimate an average of squared conditional covariances, it is tempting to square each residual score. However, $E(\eta_{\theta i}^2\mid Z_i=z)=\gamma_\theta(z)^2+\operatorname{Var}(\eta_{\theta i}\mid Z_i=z)$.
The variance term can remain positive under the null. We avoid this term by multiplying scores from two distinct observations:
\[
 E(\eta_{\theta i}\eta_{\theta\ell}\mid Z_i,Z_\ell)
   =\gamma_\theta(Z_i)\gamma_\theta(Z_\ell),\quad i\ne\ell.
\]
When $Z_i$ and $Z_\ell$ are close and $\gamma_\theta$ varies smoothly, this product approximates $\gamma_\theta(Z_i)^2$. For a bandwidth $h_{Q,n}>0$, let $K_{Q,n}(z,z')=\mathbbm1\{d_Z(z,z')\le h_{Q,n}\}$. We use an exponent $d$ describing the probability of finding a nearby conditioning value: Assumption~\ref{asmp:global-regularity}(i) requires $c_Zh^d\le P_Z\{B_Z(z,h)\}\le C_Zh^d$ for small $h$, where $B_Z(z,h)=\{z':d_Z(z,z')\le h\}$. The statistic combines these nearby pairs within each fold:
\begin{equation}
 Q_n=
 \frac1{M_nh_{Q,n}^d}\sum_{\theta\in\Theta_n}\sum_{q=1}^K
  \frac1{n(N_q-1)}
  \sum_{\substack{i,\ell\in\mathcal I_q\\i\ne\ell}}
  K_{Q,n}(Z_i,Z_\ell)
  \widehat\eta_{\theta i}\widehat\eta_{\theta\ell}.
 \label{eq:Q-statistic}
\end{equation}
For each profile and fold, the sum over distinct ordered pairs is divided by $N_q(N_q-1)$. The fold averages are combined with weights $N_q/n$ and then averaged over profiles. Both observations in a pair therefore use conditional probabilities estimated from the same training sample. The expected fraction of pairs retained by $K_{Q,n}$ lies between $c_Zh_{Q,n}^d$ and $C_Zh_{Q,n}^d$. We include $h_{Q,n}^{-d}$ so that the mean of the statistic can be compared directly with the target $\mathcal T_{M,n}$ as the bandwidth decreases. This factor is useful for stating the theory; as shown below, it cancels from the bootstrap $p$-value.

The construction also has a graph interpretation. Observations are vertices, and two observations in the same fold are connected when their $Z$-values are within distance $h_{Q,n}$. Each edge contributes the average product of its two residual scores over the profiles. The statistic $Q_n$ adds these contributions across the conditioning space. We call it the global statistic because it accumulates many small conditional covariances across all profiles and locations.

Even with known conditional probabilities, the expectation of $Q_n$ over the observations need not equal $\mathcal T_{M,n}$. See Proposition~\ref{prop:global-population}. Let $Q_n^o$ denote the same statistic as $Q_n$ with the true scores
$\eta_{\theta i}$ in place of $\widehat\eta_{\theta i}$. Under $H_0$,
$E_P(Q_n^o\mid\Theta_n)=0$. Under the smoothness conditions in the next
section, Proposition~\ref{prop:global-population} gives
\[
 E_P(Q_n^o\mid\Theta_n)
 \ge c_w\mathcal T_{M,n}-C_Dh_{Q,n}^{2\alpha},
 \quad c_w,C_D>0.
\]
The term $C_Dh_{Q,n}^{2\alpha}$ accounts for using nearby, rather than identical, conditioning values. Thus the mean is positive when
$\mathcal T_{M,n}>(C_D/c_w)h_{Q,n}^{2\alpha}$.
This motivates rejecting for large positive values of $Q_n$. We control the effect of estimating the scores in the theory section.

To decide how large is large enough, we need a rejection threshold that
accounts for random variation under $H_0$. The distribution of $Q_n$ depends on
the unknown joint law $P$, so we approximate it using a multiplier
bootstrap. This observation-level weighting follows the weighted bootstrap construction for quadratic $U$-statistics \citep{DehlingMikosch1994}. Draw independent weights $\xi_1,\ldots,\xi_n\sim N(0,1)$,
independently of the data, multiply all scores from observation $i$ by
$\xi_i$, and recompute the quadratic statistic:
\begin{equation}
 Q_n^*=
 \frac1{M_nh_{Q,n}^d}\sum_{\theta\in\Theta_n}\sum_{q=1}^K
  \frac1{n(N_q-1)}
  \sum_{\substack{i,\ell\in\mathcal I_q\\i\ne\ell}}
  K_{Q,n}(Z_i,Z_\ell)\xi_i\xi_\ell
  \widehat\eta_{\theta i}\widehat\eta_{\theta\ell}.
 \label{eq:Q-bootstrap}
\end{equation}
With the observed data held fixed, we repeatedly generate new multipliers and compute \(Q_n^*\). The resulting bootstrap distribution approximates how \(Q_n\) would vary across repeated samples under the null hypothesis. It therefore provides a reference for deciding whether the observed statistic is unusually large and allows us to determine a rejection threshold or calculate a \(p\)-value without knowing the exact null distribution. Write \(\P^*\) and \(\E^*\) for probability and expectation over the multipliers, with the data, profiles, folds, and fitted conditional probabilities held fixed. The ideal bootstrap $p$-value is
$\widehat p_n^{(Q)}=P^*(Q_n^*\ge Q_n)$. Because $h_{Q,n}^d>0$, $\{Q_n^*\ge Q_n\}=\{h_{Q,n}^dQ_n^*\ge h_{Q,n}^dQ_n\}$.
Hence omitting $h_{Q,n}^{-d}$ from both statistics leaves the $p$-value
unchanged, and computing the test does not require knowing $d$.
With $B_{\mathrm{boot}}$ independent bootstrap repetitions, use
\[
 p^{(Q)}=
 \frac{1+\sum_{b=1}^{B_{\mathrm{boot}}}
          \mathbf1\{Q_{n,b}^*\ge Q_n\}}
      {B_{\mathrm{boot}}+1}.
\]
The global test rejects at nominal level $\alpha_0$ when $p^{(Q)}\le\alpha_0$.

\section{Theory of the global test}
\label{sec:global-theory}
We first study the mean and variance of the global statistic when the conditional profile probabilities are known. We then show that estimating these probabilities still allows the multiplier bootstrap to control the probability of rejecting a true null hypothesis. Finally, we determine how small the conditional dependence can be while remaining detectable, and prove that no test can improve this rate uniformly over the model class.

Recall that $P$ is the joint distribution of $O=(X,Y,Z)$, and $P_Z$ is its marginal distribution on $\mathcal Z$. The probability measure $\nu$ on $\Theta$ is fixed. Using the profile indicators defined earlier, write
$m_{\theta,P}(z)=\E_P\{A_\theta(X)\mid Z=z\}$, $n_{\theta,P}(z)=\E_P\{B_\theta(Y)\mid Z=z\}$, and $e_{\theta,P}(z)=\E_P\{A_\theta(X)B_\theta(Y)\mid Z=z\}$. Then $\gamma_{\theta,P}=e_{\theta,P}-m_{\theta,P}n_{\theta,P}$ is the
conditional covariance of the two profile indicators. We omit the argument
$P$ when working with a fixed distribution. Fix $0<\alpha\le1$, $d>0$,
and positive constants $\mathbf C=(D_Z,r_0,c_Z,C_Z,L)$. Let
$\mathfrak P_{\alpha,d}(\mathbf C)$ be a collection of joint distributions
that satisfy the following assumption with these same constants.

\begin{assumption}
\label{asmp:global-regularity}
For every $P\in\mathfrak P_{\alpha,d}(\mathbf C)$:
\begin{enumerate}
\item[(i)] The support of $P_Z$ has diameter at most $D_Z$, and
$c_Zr^d\le P_Z\{B_Z(z,r)\}\le C_Zr^d$, for $z\in\operatorname{supp}(P_Z)$ and $0<r\le r_0$.
\item[(ii)] The conditional probabilities $m_{\theta,P}(z)$,
$n_{\theta,P}(z)$, and $e_{\theta,P}(z)$ can be chosen to be jointly
measurable in $(\theta,z)$ and, for $\nu$-almost every $\theta$, to satisfy $|f(z)-f(z')|\le L\{d_Z(z,z')\}^\alpha$, for $z,z'\in\operatorname{supp}(P_Z)$ and $f=m_{\theta,P}$, $n_{\theta,P}$, or $e_{\theta,P}$.
\end{enumerate}
\end{assumption}

Condition (i) says that the probability of observing $Z$ within distance $r$ of a given point is of order $r^d$. The exponent $d$ therefore determines how many observations are available in a small neighborhood; it need not be an integer. Condition (ii) says that the conditional probabilities change slowly when the conditioning values are close. The same is then true for $\gamma_\theta$. Using common constants allows us to bound testing errors over the whole model class, rather than for only one fixed distribution.
We write
\[
 \mathcal T(P)=\int_\Theta \E_P\{\gamma_{\theta,P}(Z)^2\}\,d\nu(\theta),
 \qquad
 \mathcal T_{M,n}(P)=\frac1{M_n}\sum_{\theta\in\Theta_n}
                         \E_P\{\gamma_{\theta,P}(Z)^2\}.
\]
These are the same targets from Section~\ref{sec:global-method} with their dependence on $P$ made explicit. For fixed $P$, the first quantity is deterministic. The second is random because the profiles are sampled, and is fixed once those profiles are given. The null class and the alternatives considered below are
\[
 \begin{split}
 \mathfrak P_0
   &=\{P\in\mathfrak P_{\alpha,d}(\mathbf C):
                  X\perp\!\!\!\perp Y\mid Z\},\\
 \mathfrak P_1(\rho)
   &=\{P\in\mathfrak P_{\alpha,d}(\mathbf C):
                  \sqrt{\mathcal T(P)}\ge\rho\},\quad \rho>0.
 \end{split}
\]
Under conditional independence, $\mathcal T(P)=0$. Hence every distribution in $\mathfrak P_1(\rho)$ violates the null, and $\rho$ specifies the minimum amount of dependence, measured by $\sqrt{\mathcal T(P)}$, in this class.

\begin{assumption}
\label{asmp:global-construction}
Suppose
\begin{enumerate}
\item[(i)] The observations $O_1,\ldots,O_n$ are independent with common law $P$. The collection $\Theta_n$ consists of $M_n$ independent draws from $\nu$ and is independent of the observations.
\item[(ii)] The sample division in Section~\ref{sec:global-method} is independent of the data. The number of folds $K$ is fixed, and their sizes satisfy $0<c_K\le N_q/n\le C_K<1$, $q=1,\ldots,K$,
where $c_K$ and $C_K$ do not depend on $n$.
\item[(iii)] The tuning sequences satisfy
\[
 k_n\rightarrow\infty,\quad k_n/n\rightarrow0,\quad
 \log(2nM_n)=o(k_n),\quad h_{Q,n}\rightarrow0,\quad
 n^2h_{Q,n}^d/\log^2 n\rightarrow\infty.
\]
\end{enumerate}
\end{assumption}

Independence of the profiles from the observations is useful when we condition on $\Theta_n$: the observations remain independent with law $P$. We can therefore analyze the indicator functions $A_\theta$ and $B_\theta$ as fixed functions, without also accounting for their selection from the observations. The parameters $k_n$ and $h_{Q,n}$ serve different purposes. The first determines how many neighbors are used to estimate each conditional probability $m_\theta,n_\theta$. The second determines which pairs contribute to $Q_n$. In the graph representation of $Q_n$, observations are vertices, and two observations in the same fold are connected when their $Z$-values are at distance at most $h_{Q,n}$. There are of order $n^2$ candidate pairs within the folds. By Assumption~\ref{asmp:global-regularity}(i), a pair is connected
with probability of order $h_{Q,n}^d$. The expected number of edges is therefore of order $n^2h_{Q,n}^d$, while the expected number of neighbors of a vertex is of order $nh_{Q,n}^d$. The last condition in Assumption~\ref{asmp:global-construction}(iii) requires the total number of edges to grow sufficiently fast, but allows $nh_{Q,n}^d$ to tend to zero. Thus the theory does not require each observation to have a growing number of neighbors.

Recall that $Q_n^o$ uses the true scores $\eta_{\theta i}$ in place of the estimated scores $\widehat\eta_{\theta i}$. We first calculate its mean and bound its variance. We then control $Q_n-Q_n^o$ to establish the testing guarantees for the statistic that is actually computed. For brevity, put $h=h_{Q,n}$ and
$K_h(z,z')=\mathbbm1\{d_Z(z,z')\le h\}$. For two independent draws
$Z,Z'$ from $P_Z$, define
\[
 S_{Q,n}^{\mathrm{pair}}
   =\frac1{M_nh^d}\sum_{\theta\in\Theta_n}
        \E_P\{K_h(Z,Z')\gamma_\theta(Z)\gamma_\theta(Z')\}.
\]
This is the average product of conditional covariances at nearby
conditioning values. To compare it with the average of squared
covariances, define
\[
 \begin{split}
 &w_h(z)=\frac{P_Z\{B_Z(z,h)\}}{h^d},\quad
 \mathcal T_{M,n}^{w_h}
    =\frac1{M_n}\sum_{\theta\in\Theta_n}
          \E_P\{w_h(Z)\gamma_\theta(Z)^2\},\\
 &\mathfrak D_{M,n}(h)
    =\frac1{2M_nh^d}\sum_{\theta\in\Theta_n}
       \E_P\!\left[K_h(Z,Z')
          \{\gamma_\theta(Z)-\gamma_\theta(Z')\}^2\right].
 \end{split}
\]
The weight $w_h(z)$ accounts for the probability of finding an independent
$Z'$ within distance $h$ of $z$.
The quantity $\mathfrak D_{M,n}(h)$ measures how much the two conditional
covariances can differ within a pair. In these expectations, the sampled profiles are held fixed and only $Z,Z'$ are averaged over.

\begin{proposition}
\label{prop:global-population}
Under Assumptions~\ref{asmp:global-regularity}
and~\ref{asmp:global-construction}, for every
$P\in\mathfrak P_{\alpha,d}(\mathbf C)$ and almost every realization of $\Theta_n$,
\begin{equation}
 \E_P(Q_n^o\mid\Theta_n)
    =S_{Q,n}^{\mathrm{pair}}
    =\mathcal T_{M,n}^{w_h}-\mathfrak D_{M,n}(h).
 \label{eq:global-signal-identity}
\end{equation}
There are positive constants $c_w,C_w,C_D$, depending only on $\alpha,d,\mathbf C$, such that, for all sufficiently large $n$ with $h\le r_0$,
\begin{equation}\label{td}
 c_w\mathcal T_{M,n}\le\mathcal T_{M,n}^{w_h}
       \le C_w\mathcal T_{M,n},\quad
 0\le\mathfrak D_{M,n}(h)\le C_Dh^{2\alpha}.
\end{equation}
In particular,
\begin{equation}
 c_w\mathcal T_{M,n}-C_Dh^{2\alpha}
       \le \E_P(Q_n^o\mid\Theta_n)\le C_w\mathcal T_{M,n}.
 \label{eq:global-signal-bounds}
\end{equation}
There is also a constant $C_F$, depending only on $\alpha,d,\mathbf C,K,c_K,C_K$, such that
\begin{equation}
 \E_P\!\left[
    \{Q_n^o-S_{Q,n}^{\mathrm{pair}}\}^2
       \,\middle|\,\Theta_n
 \right]
 \le C_F\left(\frac{\mathcal T_{M,n}}n+V_{Q,n}^2\right).
 \label{eq:global-oracle-moment}
\end{equation}
None of these constants depends on $P$, $n$, or the realized $\Theta_n$.
\end{proposition}

The expectations and variance in the proposition are conditional on $\Theta_n$, so $\mathcal T_{M,n}$ is fixed in these calculations. In the variance bound (\ref{eq:global-oracle-moment}),
\begin{equation*}
V_{Q,n}=1/(nh^{d/2}).
\end{equation*}
Under the null, $E_P(\eta_{\theta i}\mid Z_i)=\gamma_\theta(Z_i)=0$ almost surely, so both $\mathcal{T}_{M,n}$ and $S_{Q,n}^{\mathrm{pair}}$ are zero.  The variance bound (\ref{eq:global-oracle-moment}) then reduces to $\operatorname{Var}_P(Q_n^o\mid\Theta_n)\le C_FV_{Q,n}^2$.
Thus $V_{Q,n}$ bounds the size of the random fluctuation of $Q_n^o$ under the null. Its form can also be understood by counting pairs. There are approximately $n^2h^d$ included pairs, each with a weight of order $1/(n^2h^d)$. Under the null, contributions from distinct unordered pairs have covariance zero, including pairs that share one observation, because the true scores have conditional mean zero. Adding the pair variances gives the order $1/(n^2h^d)=V_{Q,n}^2$.

The mean identity \eqref{eq:global-signal-identity} explains why nearby pairs can detect conditional dependence. The product $\gamma_\theta(Z)\gamma_\theta(Z')$ approximates $\gamma_\theta(Z)^2$ when $Z$ and $Z'$ are close. The identity
$ab=\{a^2+b^2-(a-b)^2\}/2$ separates their contribution into the weighted average $\mathcal T_{M,n}^{w_h}$ and the subtraction $\mathfrak D_{M,n}(h)$. Assumption~\ref{asmp:global-regularity}(i) gives $c_Z\le w_h(z)\le C_Z$, while part (ii) bounds $\mathfrak D_{M,n}(h)$ by $C_Dh^{2\alpha}$. These together give (\ref{td}). In particular, as long as 
$\mathcal T_{M,n}\ge(2C_D/c_w)h^{2\alpha}$, we have $\E_P(Q_n^o\mid\Theta_n)\ge (c_w/2)\mathcal T_{M,n}>0.$
Thus the mean of $Q_n^o$ remains positive once $\mathcal T_{M,n}$ exceeds a certain bound stated above.

We next show that the bootstrap estimates the null distribution. This requires the estimation errors of $k$NN to be small relative to the actual standard deviation of $Q_n^o$. The bound $V_{Q,n}$ only gives an upper bound on the standard deviation of $Q_n^o$. To obtain a corresponding lower bound, use two independent observations $O_1,O_2$ to define
\begin{equation*}
 \tau_{P,M,n}^2
 =\frac1{h^d}\E_P\!\Big\{
 K_h(Z_1,Z_2)
 \Big(\frac1{M_n}\sum_{\theta\in\Theta_n}
       \eta_{\theta 1}\eta_{\theta 2}\Big)^2
 \,\Big|\,\Theta_n\Big\}.
 \label{eq:global-aggregate-variance}
\end{equation*}
This is the second moment of the contribution from one pair, averaged over profiles and normalized by $h^d$. Under the null, it determines the variance exactly. For any fixed allocation to folds, let
\begin{equation*}
 \begin{split}
 s_{P,n}^2
 :=\operatorname{Var}_P(Q_n^o\mid\Theta_n,\mathcal I_1,\ldots,\mathcal I_K)=2\tau_{P,M,n}^2 V_{Q,n}^2
       \sum_{q=1}^K\frac{N_q}{N_q-1}.
 \end{split}
 \label{variance_of_Qno}
\end{equation*}
The last sum tends to $K$. The factor $V_{Q,n}$ records the dependence on $n$ and $h$, while $\tau_{P,M,n}$ records the variation in the selected profile scores. For example, if those scores are all zero, then $\tau_{P,M,n}=s_{P,n}=0$. The next assumption prevents this variation from vanishing under the null.

\begin{assumption}
\label{asmp:global-null}
There is a constant $c_\tau>0$ such that $\sup_{P\in\mathfrak P_0}
 P_{\Theta_n}\{\tau_{P,M,n}<c_\tau\}\rightarrow0$,
where $P_{\Theta_n}$ denotes probability over the sampled profiles.
\end{assumption}

Assumption~\ref{asmp:global-null}, the bound $\tau_{P,M,n}^2\le C_Z$, and \eqref{variance_of_Qno} imply, with probability tending to one over the profiles,
$\sqrt{2K}\,c_\tau V_{Q,n}\le s_{P,n}
       \le 2\sqrt{KC_Z}\,V_{Q,n}$.
We will show that $Q_n-Q_n^o=o_P(V_{Q,n})$ under the null. The lower bound on $s_{P,n}$ then gives $(Q_n-Q_n^o)/s_{P,n}=o_P(1)$, which is the comparison needed to transfer a distributional approximation from $Q_n^o$ to $Q_n$. This is vital for the theory of bootstrap validity. The assumption concerns the average over profiles; it does not require every profile to have positive variance.

In the next theorem, $\P_P$ include the observations with law $P$, the sampled profiles, the fold allocation if random, and any Gaussian draws used to compute the simulated $p$-value. Set
\begin{equation*}
 \bar r_{M,n}
    =\sqrt{\log(2nM_n)/k_n}
       +\left(k_n/n\right)^{\alpha/d}.
 \label{eq:global-estimation-rate}
\end{equation*}
Under Assumptions~\ref{asmp:global-regularity} and~\ref{asmp:global-construction}, the largest error in estimating $m_\theta(z),n_\theta(z)$ using $k$NN over observations, profiles, and folds, is $O_P(\bar r_{M,n})$, uniformly over the model class. The first term in $\bar r_{M,n}$ is the sampling error from averaging $k_n$ observations; the logarithm accounts for bounding all these errors at once. Its second term is the error from using neighbors whose $Z$-values differ from the point being evaluated. The radius needed to include $k_n$ neighbors is of order $(k_n/n)^{1/d}$, which gives the error $(k_n/n)^{\alpha/d}$ under Assumption~\ref{asmp:global-regularity}(ii).

\begin{theorem}
\label{thm:uniform-size-Q}
Suppose Assumptions~\ref{asmp:global-regularity}--\ref{asmp:global-null} hold
and
\begin{equation}
 \bar r_{M,n}^4=o(V_{Q,n}).
 \label{eq:global-negligible-errors}
\end{equation}
For every $\varepsilon>0$,
\begin{equation}
 \sup_{P\in\mathfrak P_0}
 \P_P\!\Big\{
   \sup_{t\in\mathbb R}
   \left|\P_P(Q_n\le t\mid\Theta_n)-\P^*(Q_n^*\le t)\right|
       >\varepsilon
 \Big\}\rightarrow0.
 \label{eq:global-uniform-bootstrap}
\end{equation}
Consequently, for every fixed $\alpha_0\in(0,1)$,
\begin{equation}
 \limsup_{n\to\infty}\sup_{P\in\mathfrak P_0}
 \P_P(\widehat p_n^{(Q)}\le\alpha_0)\le\alpha_0.
 \label{eq:global-uniform-size}
\end{equation}
The same bound holds with $p^{(Q)}$ in place of $\widehat p_n^{(Q)}$ if
$B_{\mathrm{boot}}\to\infty$.
\end{theorem}

Equation~\eqref{eq:global-uniform-bootstrap} says that the bootstrap distribution computed from the data approximates the distribution of $Q_n$ under repeated sampling when the null is true. Therefore, rejecting when the bootstrap $p$-value is at most $\alpha_0$ has asymptotic false rejection probability at most $\alpha_0$. The bound applies to the largest false rejection probability among distributions in $\mathfrak P_0$.

The fourth power in \eqref{eq:global-negligible-errors} follows from the way the scores are constructed. Each conditional probability estimate has error $O_P(\bar r_{M,n})$. The conditional mean of an estimated score contains the product of two such errors, and the statistic multiplies scores from two observations. This produces a null bias of order $\bar r_{M,n}^4$. Requiring $\bar r_{M,n}^4=o(V_{Q,n})$ makes that bias negligible relative to the random fluctuations of $Q_n^o$, so errors in the estimated probabilities are not mistaken for evidence of conditional dependence.

The proof makes three comparisons. First, it shows that replacing the estimated conditional probabilities by their true values changes $Q_n$ by $o_P(V_{Q,n})$. For the next comparison, let $Q_n^{o,*}$ denote the bootstrap statistic computed using the true scores $\eta_{\theta i}$. Under the null, both $Q_n^o/s_{P,n}$ and $Q_n^{o,*}/s_{P,n}$ converges in distribution to $N(0,1)$. Finally, replacing the true scores in $Q_n^{o,*}$ by the estimated scores changes the bootstrap statistic $Q_n^*$ by an amount also negligible relative to $V_{Q,n}$. These comparisons give the result for the actual statistics $Q_n$ and $Q_n^*$. 

We now turn to power: how large must $\mathcal T(P)$ be for the test to reject with high probability? We first work with the finite-profile target $\mathcal T_{M,n}$. By \eqref{eq:global-signal-bounds}, the mean of $Q_n^o$ is at least $c_w\mathcal T_{M,n}-C_Dh^{2\alpha}$. Hence a sufficiently large $\mathcal T_{M,n}$ relative to $h^{2\alpha}$ makes the mean positive. Also, the signal $\mathcal T_{M,n}$ must exceed the sampling errors. The variance bound in \eqref{eq:global-oracle-moment} gives two fluctuation terms $\sqrt{\mathcal T_{M,n}/n}$ and $V_{Q,n}$. The first is small compared with $\mathcal{T}_{M,n}$ once $n\mathcal T_{M,n}\rightarrow \infty$. Therefore we should balance the remaining two terms: $h^{2\alpha}$ and $V_{Q,n}$, w.r.t. the bandwidth $h$. Equating their orders gives
\begin{equation}
 h\asymp n^{-2/(4\alpha+d)},\quad
 \rho_n=n^{-2\alpha/(4\alpha+d)},\quad
 h^{2\alpha}\asymp V_{Q,n}\asymp\rho_n^2.
 \label{eq:global-optimal-balance}
\end{equation}
This calculation suggests that the test can detect $\mathcal T_{M,n}$ of order $\rho_n^2$, or equivalently $\sqrt{\mathcal T_{M,n}}$ of order $\rho_n$. Since $n\rho_n^2=n^{d/(4\alpha+d)}\rightarrow\infty$, the condition $n\mathcal T_{M,n}\rightarrow\infty$ also holds when $\mathcal T_{M,n}$ is of order $\rho_n^2$. At this bandwidth, $n^2h^d\asymp n^{8\alpha/(4\alpha+d)}$, which satisfies the last condition in Assumption~\ref{asmp:global-construction}(iii).

We state the power guarantee in terms of $\mathcal T(P)$, which averages
over all profiles under $\nu$. We must therefore control the difference
between $\mathcal T_{M,n}(P)$ and $\mathcal T(P)$, to ensure that the
sampled profiles retain enough of the population signal. The profiles are
independent draws from $\nu$, and
$0\le \E_P\{\gamma_{\theta,P}(Z)^2\}\le1/16$. Bernstein's inequality \citep{BoucheronLugosiMassart2013} gives, for $\mathcal T(P)>0$,
\[
 \P_{\Theta_n}\!\big\{
 |\mathcal T_{M,n}(P)-\mathcal T(P)|>\mathcal T(P)/2
 \big\}\le2\exp\{-cM_n\mathcal T(P)\},
\]
where $c>0$ is independent of $P$. Thus $M_n\mathcal T(P)\rightarrow\infty$ ensures $\frac12\mathcal T(P)\le\mathcal T_{M,n}(P)\le\frac32\mathcal T(P)$
with probability tending to one. At the proposed detection rate,
$\mathcal T(P)$ is of order $\rho_n^2$, giving the requirement $M_n\rho_n^2\to\infty$. Combining this profile approximation with the bandwidth balance in \eqref{eq:global-optimal-balance} gives the following theorem.

\begin{theorem}
\label{thm:uniform-global-upper}
Fix $\alpha_0,\beta_0\in(0,1)$. Suppose
Assumptions~\ref{asmp:global-regularity} and~\ref{asmp:global-construction}
hold, and choose
\begin{equation}
 \begin{split}
 h\asymp n^{-2/(4\alpha+d)},\quad k_n\asymp n^{2\alpha/(2\alpha+d)}
                 \{\log(2nM_n)\}^{d/(2\alpha+d)}.
 \end{split}
 \label{eq:global-tuning}
\end{equation}
Assume also
\begin{equation}
 \log(2nM_n)=O(\log n),\quad M_n\rho_n^2\longrightarrow\infty,
 \quad \rho_n=n^{-2\alpha/(4\alpha+d)}.
 \label{eq:global-dictionary-growth}
\end{equation}
There exists a finite constant $C_{\alpha_0,\beta_0}$, depending only on
the fixed error levels, $\alpha,d,c_h,\mathbf C,K,c_K,C_K$, and the constants in the choice of $k_n$, such that
\begin{equation}
 \limsup_{n\to\infty}
 \sup_{P\in\mathfrak P_1(C_{\alpha_0,\beta_0}\rho_n)}
 \P_P(\widehat p_n^{(Q)}>\alpha_0)\le\beta_0.
 \label{eq:global-uniform-power}
\end{equation}
The same conclusion holds for $p^{(Q)}$ if $B_{\mathrm{boot}}\to\infty$.
\end{theorem}

The theorem states that the probability of rejecting the null is
asymptotically at least $1-\beta_0$ whenever
$\sqrt{\mathcal T(P)}\ge C_{\alpha_0,\beta_0}\rho_n$, uniformly over the model class. The chosen $k_n$ balances the two terms in
$\bar r_{M,n}$ and gives $\bar r_{M,n}=O\!\big[n^{-\alpha/(2\alpha+d)}\{\log(2nM_n)\}^{\alpha/(2\alpha+d)}\big]$. This satisfies \eqref{eq:global-negligible-errors} at the stated bandwidth, so estimating the conditional probabilities does not require a larger signal than the one in the theorem. The profile requirement can be met by taking $M_n\asymp n^\zeta$ for any fixed
$\zeta>4\alpha/(4\alpha+d)$.

In the last part of this section, we show that this detection rate cannot be improved uniformly over the model class. To do this, we construct distributions for which testing conditional independence is difficult. It is enough to consider $X$ and $Y$ taking two values each, while $Z$ remains in the original metric space. Choose
distinct points $x_-,x_+\in\mathcal X$ and $y_-,y_+\in\mathcal Y$, and set
\[
 \Delta_X(\theta)=A_\theta(x_+)-A_\theta(x_-),\quad
 \Delta_Y(\theta)=B_\theta(y_+)-B_\theta(y_-),
\]
with $\pi_\nu=\nu\{\theta:|\Delta_X(\theta)\Delta_Y(\theta)|=1\}>0$. This condition says that a positive proportion of profiles distinguish both values of $X$ and both values of $Y$. It holds, for example, if $\nu$ has full support and both observation spaces contain two distinct points. Let $\mu$ be a probability measure on $\mathcal Z$ whose support $\mathcal S$ satisfies Assumption~\ref{asmp:global-regularity}(i), with the
same constants. Define
\[
 \mathcal H^\alpha(L;\mathcal S)
  =\left\{g:\|g\|_\infty\le\tfrac12,\
        |g(z)-g(z')|\le L\{d_Z(z,z')\}^\alpha
        \text{ for all }z,z'\in\mathcal S\right\}.
\]
For each $g$ in this class, let $P_g$ be the law given by $Z\sim\mu$ and
\begin{equation}
 P_g(X=x_a,Y=y_b\mid Z=z)=\tfrac14\{1+abg(z)\},
 \quad a,b\in\{-1,1\},
 \label{eq:global-binary-submodel}
\end{equation}
where $x_{-1}=x_-$, $x_1=x_+$, and similarly for $y$. Each value of $X$ and each value of $Y$ has conditional probability $1/2$. The function $g(z)$ determines their conditional dependence: $g(z)=0$ gives conditional independence at $z$, while a nonzero $g(z)$ gives dependence.
Direct calculation yields $\gamma_{\theta,P_g}(z)=\Delta_X(\theta)\Delta_Y(\theta)g(z)/4$ and $\mathcal T(P_g)=\pi_\nu\|g\|_{L_2(\mu)}^2/16$.
The conditional marginal profile probabilities are constant in $z$.
Since $|\Delta_X\Delta_Y|\le1$, the smoothness bound for $g$ also gives
the required bound for the joint profile probabilities. Hence every
$P_g$ satisfies Assumption~\ref{asmp:global-regularity}.
Testing conditional independence within this family is therefore
equivalent to testing $g=0$, with the size of $g$ measured by
$\|g\|_{L_2(\mu)}$. To use this family for a lower bound, we require that
it be contained in the model class, as stated in the following theorem.

\begin{theorem}
\label{thm:minimax-lower}
Suppose Assumption~\ref{asmp:global-regularity} holds and
$\mathfrak P_{\alpha,d}(\mathbf C)$ contains the family
$\{P_g:g\in\mathcal H^\alpha(L;\mathcal S)\}$ constructed above, with $\pi_\nu>0$ and the stated conditions on $\mu$. Fix
$\alpha_0,\beta_0\in(0,1)$ with $\alpha_0+\beta_0<1$, and put
$\rho_n=n^{-2\alpha/(4\alpha+d)}$. There exists $c_{\alpha_0,\beta_0}>0$, depending only on the fixed error levels and the constructed family, such that every sequence of possibly
randomized tests $\varphi_n\in[0,1]$, based on $O_1,\ldots,O_n$ and
auxiliary randomization independent of the observations and with a law that does not depend on $P$, satisfying
\[
 \limsup_{n\to\infty}\sup_{P\in\mathfrak P_0}
                          \E_P(\varphi_n)\le\alpha_0
\]
obeys
\begin{equation}
 \liminf_{n\to\infty}
 \sup_{P\in\mathfrak P_1(c_{\alpha_0,\beta_0}\rho_n)}
                          \E_P(1-\varphi_n)\ge\beta_0.
 \label{eq:global-minimax-lower}
\end{equation}
If, in addition, Assumptions~\ref{asmp:global-construction}
and~\ref{asmp:global-null} hold with the choices in
\eqref{eq:global-tuning}--\eqref{eq:global-dictionary-growth}, then
$\rho_n$ is a uniform minimax separation rate for
$(\mathfrak P_0,\mathfrak P_1)$, attained by the proposed bootstrap test. The implemented test has the same guarantees if
$B_{\mathrm{boot}}\to\infty$.
\end{theorem}

Theorems~\ref{thm:uniform-global-upper} and \ref{thm:minimax-lower} give complementary statements at the same rate $\rho_n$. At separation $\sqrt{\mathcal T(P)}\ge C_{\alpha_0,\beta_0}\rho_n$, the proposed test has asymptotic rejection probability at least $1-\beta_0$, uniformly over the alternatives. At separation $\sqrt{\mathcal T(P)}\ge c_{\alpha_0,\beta_0}\rho_n$, every test with asymptotic null rejection probability at most $\alpha_0$ fails to reject some alternatives with asymptotic probability at least $\beta_0$. The constants differ, but both statements use
$\rho_n=n^{-2\alpha/(4\alpha+d)}$. This is the meaning of the minimax separation rate here.

The lower-bound proof constructs functions $g$ with small bumps in many separated neighborhoods and varies the signs of those bumps. Each choice gives a dependent distribution. Averaging over the sign choices, however, produces a mixture of sample laws that remains close to the null law \citep{IngsterSuslina2003}. A test that rarely rejects the null therefore cannot reject all these alternatives with high probability.

\section{The maximum test: a supplement}
\label{subsec:max-validity}
The global statistic adds evidence of conditional dependence over profiles and conditioning values. This is useful when many of these contributions are small but nonzero. Dependence may instead be concentrated in a small region of the conditioning space and appear strongly in only a few profiles. Averaging over all profiles and locations can then make the overall signal small. For example, if one profile has conditional covariance approximately $a$ in a region with probability $\pi$, its contribution to $\mathcal T_{M,n}$ is approximately $\pi a^2/M_n$. We therefore supplement $Q_n$ with the maximum of local scores. 

\subsection{Construction}
\label{subsec:max-statistic}

Divide the support of $Z$ into disjoint cells
$\mathcal C_1,\ldots,\mathcal C_{J_{\max,n}}$, each with diameter at most
$h_{\max,n}$. The partition may be fixed in advance, constructed from an
independent auxiliary sample. The parameter $h_{\max,n}$ controls the size of the regions in which we average scores; it need not equal the pairwise bandwidth $h_{Q,n}$.

The maximum may use all profiles in $\Theta_n$, or a subset
$\Theta_n^{\max}\subseteq\Theta_n$ of size $1\le M_{\max,n}\le M_n$.
The subset must be selected independently of the inference observations;
selection may use the profile parameters or independent auxiliary data.
A subset is useful when some profile indicators do not vary. For example,
if $A_\theta(X)=1$ almost surely, then $m_\theta(Z)=1$ and
$\eta_{\theta i}=0$ almost surely, so this profile carries no information about
conditional dependence. The variance condition below applies only to the
profiles retained for the maximum.

For cell $j$ and fold $q$, write $\mathcal S_j=\{i:Z_i\in\mathcal C_j\}$, $\mathcal S_{jq}=\mathcal S_j\cap\mathcal I_q$, $n_j=|\mathcal S_j|$, $n_{jq}=|\mathcal S_{jq}|$.
For each retained profile, define the mean within a cell and fold, and the
mean over the whole cell, by
\[
 \widehat\Gamma_{jq\theta}
     =\frac1{n_{jq}}\sum_{i\in\mathcal S_{jq}}
                              \widehat\eta_{\theta i},\qquad
 \widehat\Gamma_{j\theta}
     =\frac1{n_j}\sum_{i\in\mathcal S_j}\widehat\eta_{\theta i}.
\]
Empty cells are omitted from the maximum. If $n_{jq}=0$, set
$\widehat\Gamma_{jq\theta}=0$; that fold contributes no terms to the sums
for this cell. The conditions used for the theory ensure that every cell
contains many observations from every fold with probability tending to one.

Since $\E_P(\eta_{\theta i}\mid Z_i)=\gamma_\theta(Z_i)$,
$\widehat\Gamma_{j\theta}$ estimates the average conditional covariance
within cell $j$. A raw mean is harder to estimate when the cell contains
fewer observations or the scores have larger variance. We account for both
by dividing each mean by its estimated standard error. Define
\begin{equation}
 \widehat\sigma_{j\theta}^{2}
   =\frac1{n_j}\sum_{q=1}^K\sum_{i\in\mathcal S_{jq}}
          (\widehat\eta_{\theta i}-\widehat\Gamma_{jq\theta})^2,\quad T_n^{(\max)}
   =\max_{j,\,\theta\in\Theta_n^{\max}}
       \frac{\sqrt{n_j}\,|\widehat\Gamma_{j\theta}|}
            {\widehat\sigma_{j\theta}\vee\underline\sigma_n},
 \label{eq:max-statistic}
\end{equation}
where $a\vee b=\max(a,b)$ and $0<\underline\sigma_n\le1$ is a
deterministic lower limit on the denominator. The lower limit prevents
division by zero or by an extremely small estimated standard deviation.
The absolute value allows either sign of conditional covariance. A large
$T_n^{(\max)}$ means that at least one local mean is large relative to its
estimated standard error.

Different folds use different fitted conditional probabilities. We therefore
estimate the variance after subtracting a separate mean within each cell
and fold. These subtractions are used only in the variance estimate and
bootstrap. The numerator of $T_n^{(\max)}$ uses the original cell mean,
so it retains the local dependence that the test is intended to detect.

Even under conditional independence, the largest of many estimated means
can be large by chance. The bootstrap estimates how large this maximum
can be under the null. In each repetition, draw independent random weights
$\xi_1,\ldots,\xi_n\sim N(0,1)$ and define
\begin{equation}
 \widehat\Gamma_{j\theta}^*
   =\frac1{n_j}\sum_{q=1}^K\sum_{i\in\mathcal S_{jq}}
      \xi_i(\widehat\eta_{\theta i}-\widehat\Gamma_{jq\theta}),\quad
 T_n^{*,(\max)}
   =\max_{j,\,\theta\in\Theta_n^{\max}}
      \frac{\sqrt{n_j}\,|\widehat\Gamma_{j\theta}^*|}
           {\widehat\sigma_{j\theta}\vee\underline\sigma_n}.
 \label{eq:max-bootstrap}
\end{equation}
The centered scores describe variation around the observed mean in each
cell and fold. The same weight $\xi_i$ multiplies every profile score from
observation $i$: if that observation is given a larger weight, all of its
contributions change together. This allows the bootstrap to represent the
correlations among the local means being compared. Using the same centered
scores in the variance estimate and the bootstrap also gives $\operatorname{Var}^*\!\big(\sqrt{n_j}\,
                  \widehat\Gamma_{j\theta}^*\big)
       =\widehat\sigma_{j\theta}^2$.
Only the random weights are redrawn. The observations, profiles, partition,
folds, and fitted conditional probabilities are kept unchanged in every
repetition. With $\P^*$ denoting probability over these weights, the ideal
and implemented $p$-values are
\[
 \widehat p_n^{(\max)}=\P^*\{T_n^{*,(\max)}\ge T_n^{(\max)}\},\qquad
 p^{(\max)}=
 \frac{1+\sum_{b=1}^{B_{\mathrm{boot}}}
       \mathbbm1\{T_{n,b}^{*,(\max)}\ge T_n^{(\max)}\}}
      {B_{\mathrm{boot}}+1}.
\]
At nominal level $\alpha_0\in(0,1)$, the maximum test rejects when
$p^{(\max)}\le\alpha_0$.

\subsection{Validity and detection of local dependence}

We first give conditions under which the maximum test controls the
probability of rejecting a true null hypothesis. Throughout this subsection,
assume the local-mass and smoothness conditions in
Assumption~\ref{asmp:global-regularity}, together with the independent profiles
and sample splitting in Assumption~\ref{asmp:global-construction}(i)--(ii).
The nearest-neighbor parameter satisfies $k_n\to\infty$, $k_n/n\to0$, and
$\log(2nM_n)=o(k_n)$. Write $p_{\max,n}=M_{\max,n}J_{\max,n}$ and $\ell_n=\log(2p_{\max,n})$. Here $p_{\max,n}$ is the number of local means being compared. The factor $\ell_n$ records the increase in the rejection threshold and approximation error as this number grows; the factor two accounts for considering both signs of each mean. Recall that $\bar r_{M,n}=\sqrt{\log(2nM_n)/k_n}+(k_n/n)^{\alpha/d}$ is the probability estimation rate used for the global test. It uses $M_n$ because the estimation bound holds simultaneously over the full collection
$\Theta_n$, even if the maximum uses fewer profiles.

To state the variance requirement, define $\bar\sigma_{j\theta}^{2}=\frac1{n_j}\sum_{i\in\mathcal S_j}\E_P(\eta_{\theta i}^2\mid Z_i)$.
Under the null, $\E_P(\eta_{\theta i}\mid Z_i)=0$. Thus
$\bar\sigma_{j\theta}^{2}$ is the conditional variance of
$n_j^{-1/2}\sum_{i\in\mathcal S_j}\eta_{\theta i}$, given the observed
$Z$-values, profiles, and folds.

\begin{assumption}
\label{asmp:max-bootstrap}
Assume
\begin{enumerate}
\item[(i)] The cell diameter bound satisfies $h_{\max,n}\to0$. There are
constants $0<c_b<C_b<\infty$ such that, with probability tending to one,
$c_bnh_{\max,n}^d\le n_{jq}\le C_bnh_{\max,n}^d$ for every cell $j$ and fold $q$.
\item[(ii)] Under the null, there is a constant $c_\sigma>0$ such that,
with probability tending to one, $\min_{j,\,\theta\in\Theta_n^{\max}}\bar\sigma_{j\theta}\ge c_\sigma$ and $0<\underline\sigma_n\le c_\sigma/2$.
\end{enumerate}
\end{assumption}

Part (i), together with the rate conditions below, ensures that each local
mean is based on a growing number of observations from every fold.
For the global statistic $Q_n$, the number of nearby pairs must grow across the sample as a whole, even if few observations have a neighbor at the pairing radius. The maximum requires more observations in each local region
because every local mean is separately estimated and compared.
Part (ii) ensures that every mean included in the maximum has a nonzero
variance, bounded below by $c_\sigma^2$. If this variance were arbitrarily small, a small absolute error in its
estimate could substantially change the ratio in $T_n^{(\max)}$.
The variance condition for the global statistic applies after averaging over profiles. It can hold even when one profile has zero variance in a
particular cell. For example, if $A_\theta(X)$ is determined by $Z$ for observations
in that cell, then $A_\theta(X)-m_\theta(Z)=0$ there and the true score has
zero variance. Thus excluding globally constant indicators alone is not
enough to ensure part (ii); the condition must hold in every cell used by
the maximum.

The local-mass assumption also gives a way to construct cells satisfying
part (i). Write $h=h_{\max,n}$ in this paragraph and choose centers
$c_1,\ldots,c_J$ in the support of $P_Z$ such that
\[
 d_Z(c_j,c_k)\ge h/2\quad(j\ne k),\quad
 \min_{1\le j\le J}d_Z(z,c_j)\le h/2
       \quad\text{for every }z\in\operatorname{supp}(P_Z).
\]
The first condition separates the centers. The second says that every
point of the support is within distance $h/2$ of at least one center.
Assign each point to its nearest center, with a fixed rule for ties.
Every point assigned to $c_j$ is within distance $h/2$ of it, so two points
in the same cell are at distance at most $h$. Thus $h$ bounds the cell
diameter; the center separation in this construction is $h/2$.
Moreover, the cell containing $c_j$ contains $B_Z(c_j,h/8)$ and is contained
in $B_Z(c_j,h/2)$, with both balls restricted to the support. For all
sufficiently small $h$, $c_Z(h/8)^d\le P_Z(\mathcal C_j)\le C_Z(h/2)^d$.

\begin{theorem}
\label{thm:max-bootstrap-validity}
Suppose the regularity and estimation conditions stated above and
Assumption~\ref{asmp:max-bootstrap} hold under
$H_0:X\perp\!\!\!\perp Y\mid Z$. Assume also
\begin{equation}
 \ell_n^7/(nh_{\max,n}^d)\rightarrow0,\quad
 \bar r_{M,n}\ell_n\rightarrow0,\quad
 \sqrt{nh_{\max,n}^d\ell_n}\,\bar r_{M,n}^{2}\rightarrow0.
 \label{eq:max-explicit-rates}
\end{equation}
The convergences in \eqref{eq:max-explicit-rates} are in probability
when the numbers of retained profiles or cells are random.
For every fixed $\alpha_0\in(0,1)$,
\begin{equation}
 \limsup_{n\to\infty}
 \P_P\{\widehat p_n^{(\max)}\le\alpha_0\}\le\alpha_0.
 \label{eq:max-size}
\end{equation}
The same conclusion holds with $p^{(\max)}$ in place of
$\widehat p_n^{(\max)}$ if $B_{\mathrm{boot}}\to\infty$.
\end{theorem}

The first condition in \eqref{eq:max-explicit-rates} allows the joint
distribution of the local means to be approximated by normal variables,
even when the number of means grows with $n$. The exponent seven comes
from the approximation bound used in the proof
\citep{ChernozhukovChetverikovKato2013,ChernozhukovChetverikovKato2017}.
The other two conditions ensure that replacing the true probabilities and
standard deviations by estimates does not change the rejection probability
asymptotically. In particular, the conditional mean error of a residual
score is $O_P(\bar r_{M,n}^2)$. After multiplication by $\sqrt{n_j}$,
its contribution is $O_P(\sqrt{nh_{\max,n}^d}\,\bar r_{M,n}^2)$.
The last condition makes it small enough for simultaneous comparison
of all $p_{\max,n}$ local means. 

The proof first uses the true scores. Under the null, fixing the $Z$-values leaves independent, mean-zero scores across observations. The joint distribution of their local averages can therefore be compared with that of normal variables having the same covariances. The bootstrap reuses each observation's multiplier across profiles to reproduce their empirical covariance structure. Gaussian comparison and anti-concentration bounds control the effect of estimating this covariance structure on the maximum \citep{ChernozhukovChetverikovKato2015}. The proof then bounds the change caused by estimating the conditional probabilities and standard deviations.

We next describe the alternatives that the maximum test can detect. Define
$\mu_{j\theta,n}=n_j^{-1}\sum_{i\in\mathcal S_j}\gamma_\theta(Z_i)$.
This is the average true conditional covariance at the observed $Z$-values
in cell $j$. It is the quantity estimated by
$\widehat\Gamma_{j\theta}$. The definition applies even when the observed
$Z$-values are used to construct the cells. For a fixed or independently
constructed partition, it approximates
$\E_P\{\gamma_\theta(Z)\mid Z\in\mathcal C_j\}$.

\begin{theorem}
\label{thm:max-power}
The distribution $P=P_n$ may vary with $n$, with the regularity constants
held fixed. Suppose the regularity and estimation conditions stated above,
Assumption~\ref{asmp:max-bootstrap}(i), and
\eqref{eq:max-explicit-rates} hold. If
\begin{equation}
\max_{j,\,\theta\in\Theta_n^{\max}}\sqrt{n_j}\,|\mu_{j\theta,n}|/\sqrt{\ell_n}\xrightarrow{P}\infty,
 \label{eq:max-signal-condition}
\end{equation}
then, for every fixed $\alpha_0\in(0,1)$,
\[
 \P_P\{\widehat p_n^{(\max)}\le\alpha_0\}\longrightarrow1.
\]
The same conclusion holds for $p^{(\max)}$ if
$B_{\mathrm{boot}}\to\infty$.
\end{theorem}

The theorem requires a large mean in only one cell and one retained
profile. Averaging $n_j$ observations gives an estimation error of order
$n_j^{-1/2}$. Taking the maximum over $p_{\max,n}$ means adds the factor
$\sqrt{\ell_n}$, because one of many estimated means can be large by
chance. Condition~\eqref{eq:max-signal-condition} therefore requires at
least one true local mean to exceed the simultaneous estimation error
$\sqrt{\ell_n/n_j}$ by a factor tending to infinity.

To see why this condition gives power tending to one, let
$c_{1-\alpha_0}^{*,\max}$ be the conditional $(1-\alpha_0)$-quantile of
$T_n^{*,(\max)}$. The scores lie in $[-1,1]$, and
$\widehat\sigma_{j\theta}\le1$. Each standardized bootstrap mean is normal
with variance $\frac{\widehat\sigma_{j\theta}^{2}}
      {(\widehat\sigma_{j\theta}\vee\underline\sigma_n)^2}\le1$.
A normal tail bound, summed over the $p_{\max,n}$ local means, gives $c_{1-\alpha_0}^{*,\max}
      \le\sqrt{2\log(2p_{\max,n}/\alpha_0)}$.
The error in estimating each local mean is
$O_P(\sqrt{\ell_n/n_j})$, simultaneously over cells and profiles, and
\eqref{eq:max-explicit-rates} makes the error from fitted conditional
probabilities smaller. Condition~\eqref{eq:max-signal-condition} thus makes
the observed maximum exceed the bootstrap quantile with probability
tending to one. This argument needs only upper bounds on the estimation
errors and bootstrap quantile. It does not require the null variance
lower bound in Assumption~\ref{asmp:max-bootstrap}(ii).

The smoothness condition relates this result to dependence at one
conditioning value. Suppose a retained profile $\theta_0$ and a point
$z_0\in\mathcal C_{j_0}$ satisfy
$|\gamma_{\theta_0}(z_0)|\ge\rho_{\max,n}$. Assumption~\ref{asmp:global-regularity}(ii)
gives
$|\gamma_\theta(z)-\gamma_\theta(z')|\le3L\{d_Z(z,z')\}^{\alpha}$.
Since the cell diameter is at most $h_{\max,n}$, we have $|\mu_{j_0\theta_0,n}|
       \ge\rho_{\max,n}-3Lh_{\max,n}^{\alpha}$.
Consequently, a sufficient condition for power tending to one is
\begin{equation*}
 \frac{\rho_{\max,n}}
 {h_{\max,n}^{\alpha}
      +\sqrt{\ell_n/(nh_{\max,n}^d)}}\rightarrow\infty.
\end{equation*}
The first term in the denominator measures the possible change in the
conditional covariance within a cell. The second is the error in estimating
a cell mean while comparing all cells and profiles. A smaller cell reduces
the first term but contains fewer observations and increases the second.
Balancing the two terms gives
\begin{equation*}
 h_{\max,n}\asymp(\ell_n/n)^{1/(2\alpha+d)}.
\end{equation*}
This signal is the pointwise covariance $|\gamma_{\theta_0}(z_0)|$, while the separation rate for the global test concerns the averaged quantity $\sqrt{\mathcal T(P)}$. The two rates describe different alternatives. The parameter conditions can be satisfied using the same conditional probability estimates as the global test. For example, if $M_n$ grows at
most polynomially in $n$, take the $k_n$ in
\eqref{eq:global-tuning} and a balanced partition with
$h_{\max,n}\asymp(\log n/n)^{1/(2\alpha+d)}$. Then
$J_{\max,n}\asymp h_{\max,n}^{-d}$, $\ell_n\asymp\log n$, and all
three conditions in \eqref{eq:max-explicit-rates} hold.

\subsection{Combining the two tests}
\label{subsec:adaptive-test}
The global test and the maximum test can be combined so that it is unnecessary to choose in advance. For a nominal level
$\alpha_0\in(0,1)$, define
\begin{equation*}
 \widehat p_n^{(\mathrm{ad})}
   =\min\Big\{1,2\min(\widehat p_n^{(Q)},
                          \widehat p_n^{(\max)})\Big\},\quad
 p^{(\mathrm{ad})}
   =\min\Big\{1,2\min(p^{(Q)},p^{(\max)})\Big\}.
\end{equation*}
Reject when $p^{(\mathrm{ad})}\le\alpha_0$. Equivalently, apply each
component test at level $\alpha_0/2$ and reject if either component rejects.
This Bonferroni rule controls the total probability of a false rejection
without requiring the two statistics to be independent. The same data and
multipliers can therefore be used for both.

\begin{corollary}
\label{cor:adaptive-validity-power}
If the conditions of Theorems~\ref{thm:uniform-size-Q}
and~\ref{thm:max-bootstrap-validity} hold under the null, then
\[
 \limsup_{n\to\infty}
 \P_P\{\widehat p_n^{(\mathrm{ad})}\le\alpha_0\}\le\alpha_0.
\]
For any distribution, the probability of failing to reject satisfies
\[
 \P_P\{\widehat p_n^{(\mathrm{ad})}>\alpha_0\}
 \le
 \min_{c\in\{Q,\max\}}
        \P_P\{\widehat p_n^{(c)}>\alpha_0/2\}.
\]
Hence the power bound for the global test in Theorem~\ref{thm:uniform-global-upper},
applied at component level $\alpha_0/2$, also holds for the combined test.
Under the alternatives in Theorem~\ref{thm:max-power}, the power of the
combined test tends to one. The corresponding conclusions hold for
$p^{(\mathrm{ad})}$ if $B_{\mathrm{boot}}\to\infty$.
\end{corollary}

Under the null, the probability that either component rejects is at most
the sum of the two rejection probabilities. This gives the level bound.
Under an alternative, the combined test fails to reject only when both
components fail to reject, which gives the power inequality.


\section{Simulation}\label{simu}
Our theoretical analysis considers a profile dictionary constructed independently of the inference sample. This separation allows us to condition on the dictionary when studying the test statistic and establishing bootstrap validity. In the numerical experiments and real-data analysis, we construct the dictionary directly from the full observed sample and reuse these observations for subsequent estimation and testing. This choice is motivated by the fact that reserving a separate construction sample would leave fewer observations for estimating the conditional means and evaluating the test statistic, which can be particularly costly when the sample size is limited.

In Section~\ref{simu} and \ref{real} in the main text, we only assess the performance of the global test since it is our main method. In the Supplement, we provide another two examples whose characteristics can fail the global test and call for the maximum test. We also provide the detailed implementation procedures of the global and the maximum tests in the Supplement, including the construction of profiles and cells, and the selection of hyperparameters such as $k_n$ and $h_{Q,n}$.

Throughout, observations $\{(X_i,Y_i,Z_i)\}_{i=1}^n$ are independent and identically distributed. Within each setting, all primitive random variables are mutually independent unless dependence is explicitly introduced. We suppress the observation index. Sometimes we write a vector $G\in\mathbb R^p$ explicitly as $G=(G_1,...,G_p)^\top$. The null hypothesis $X\indep Y\mid Z$ corresponds to $\rho=0$ where $\rho$ is a dependence parameter. We construct the following six settings.

\begin{itemize}
\item \textbf{Setting 1.} Let $T(v)=v/\|v\|_2$. Draw $G\sim N_3(0,I_3)$ and set $Z=T(\exp G)$ where the exponential is applied coordinatewise. Write $a_j=\arccos(Z_j)$ and let $s(Z)=1$ is $Z_2\geq Z_3$ and $s(Z)=-1$ otherwise. Independently of $G$, draw two vectors $U,V\in\mathbb R^3$ whose six entries are independent with common law $0.8N(1,1)+0.2N(-1,-1)$. Define
\begin{equation*}
X=T(1.5a_1\{(1-r)U_1+rs(Z)W\},a_2U_2,a_3U_3),\quad Y=T(1.5a_1V_1,a_2V-2,a_3V_3).
\end{equation*}
Under the alternative, take $r=p>0$ and $W=V_1$. The first coordinates then share an innovation whose coefficient in $X$ changes signs with $Z$. For the null model, plotted at $\rho=0$, take $r=0.2$ and draw $W$ independently from the same mixture. This gives $X\indep Y\mid Z$ and preserves the conditional marginal laws of the fixed alternative at $\rho=0.2$. All three variables lie on $\mathbb S^2$ with geodesic distance $d(u,v)=\arccos(u^\top v)$.
\end{itemize}
Setting 1 is adapted from the spherical setting in \citet{TanLiXue2026}. The follwing two settings share a common clustered construction. We fix three centers in a appropriate representation (directions on the sphere, symmetric matrices in the logarithm domain) and independently assign $X$ and $Y$ to these centers. We then add relatively small random perturbations, with their distributions modified by $Z$, and introduce conditional dependence by correlating the perturbations across $X$ and $Y$. 
\begin{itemize}
\item \textbf{Setting 2.} Let $T(v)=v/\|v\|_2$. Generate $G,U,E\sim N_3(0,I_3)$, $C_X,C_Y\sim \mathrm{Unif}\{1,2,3\}$. Define $Z=T\{(e^{G_1},e^{G_2},e^{G_3})^\top\}$, $V=\rho U+\sqrt{1-\rho^2}E$ and 
\[
A(z)=0.5 I_3+0.5\mathrm{diag}(\arccos z_1,\arccos z_2,\arccos z_3).\] With $e_j$ denoting the $j$th standard basis vector, set
\begin{equation*}
X=T\{A(Z)(e_{C_X}+0.22U)\},\quad Y=T\{A(Z)(e_{C_Y}+0.22V)\}.
\end{equation*}
Thus $X,Y,Z\in\mathbb S^2$. All three spaces are equipped with the spherical geodesic distance $d_{\mathbb S^2}(a,b)=\arccos(a^\top b)$. The independent cluster labels $C_X,C_Y$ introduce between-cluster variation, while the correlated Gaussian perturbations $U,V$ introduce within-cluster conditional dependence. The conditional marginal distributions of $X$ and $Y$ remain unchanged as $\rho$ varies.

\item \textbf{Setting 3.} Generate $G\sim N_3(0,I_3)$, $U,E\sim N_6(0,I_6)$ and $C_X,C_Y\sim \mathrm{Unif}\{1,2,3\}$. Set $Z=(|G_1|,|G_2|,|G_3|)^\top/\|G\|_2$ and $V=\rho U+\sqrt{1-\rho^2}E$. For $u\in\mathbb R^6$, define
\begin{equation*}
S(u)=\left(
    \begin{array}{ccc}
        u_1 & u_4/\sqrt{2} & u_5/\sqrt{2}\\
        u_4/\sqrt{2} & u_2 & u_6/\sqrt{2}\\
        u_5/\sqrt{2} & u_6/\sqrt{2} & u_3\\
    \end{array}
\right).
\end{equation*}
Let $L_1=\mathrm{diag}(1,-0.5,-0.5)$, $L_2=\mathrm{diag}(-0.5,1,-0.5)$, $L_3=\mathrm{diag}(-0.5,-0.5,1)$ and $D(z)=\mathrm{diag}(e^{0.025(z_1-1/\sqrt{3})},e^{0.025(z_2-1/\sqrt{3})},e^{0.025(z_3-1/\sqrt{3})})$. Generate
\begin{equation*}
X=30D(Z)\exp\{L_{C_X}+0.16S(U)\}D(Z),\quad Y=30D(Z)\exp\{L_{C_Y}+0.16S(V)\}D(Z),
\end{equation*}
where $\exp$ denotes the matrix exponential. Consequently, $X,Y\in\mathrm{Sym}^+(3)$. For $X,Y$, use the affine-invariant Riemannian distance $d_R(P,Q)=\|\log(P^{-1/2}QP^{-1/2})\|_F$ \citep{PennecFillardAyache2006}. For $Z$, use spherical geodesic distance. The conditional marginals are invariant in $\rho$; moreover, $\mathrm{Corr}(\log \det(X),\log \det(Y)\mid Z)=\rho$.
\end{itemize}

\begin{figure}
      \centering
      \includegraphics[width=0.84\textwidth]{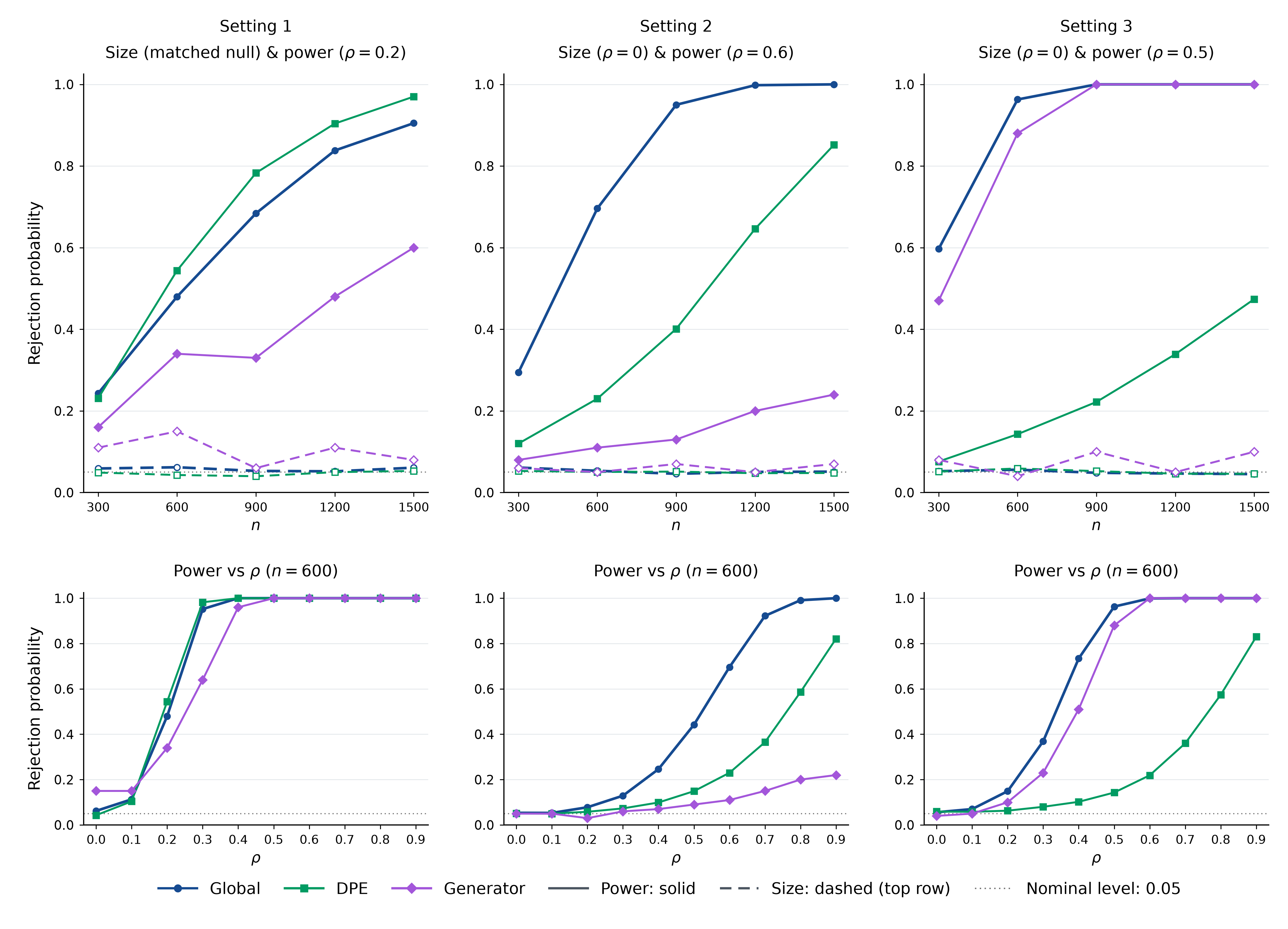}
      \caption{Empirical size and power in Settings 1--3. The upper panels vary $n$ at the null and at the indicated alternative. The lower panels show power as $\rho$ varies at $n=600$.} 
      \label{simu_13}
\end{figure}

In Settings 1--3, all three variables take values in metric spaces. We compare our global test (Global) with the distance profile embedding test (DPE) of \citet{TanLiXue2026} and the generator-based test (Generator) of \citet{ZhangYangShao2026}. We used a nominal significance level of 0.05 and sample sizes $n=300,600,900,1200,1500$, with 5000 replications per null configuration and 1000 per alternative configuration. Power curves against $\rho$ used $\rho=0.1,0.2,...,0.9$ at $n=600$. 

Results are shown in Figure~\ref{simu_13}. First we can see that across Settings 1–3, both Global and DPE have empirical sizes generally close to the nominal 5\% level, but there is a significant size inflation for Generator, reaching 15\% in Setting 1, for example.The generator-based method of \citet{ZhangYangShao2026} needs not only a Hilbert embedding, but also additional traning of generators, which introduce substantial difficulty in the conditional probability estimation and the eventual test. At the fixed alternatives, DPE leads in Setting 1 for $n\geq 600$, while Global consistently outperforms DPE in Settings 2 and 3.  The construction of Settings 2--3 concentrates conditional dependence in local perturbations while introducing substantial unrelated variation through independent cluster labels. Ball indicators at different radii can register these within-cluster changes, whereas the performance of DPE depends on the geometry induced by the reference measure and the subsequent kernel scale. In Setting 1 and 3, Generator achieves power comparable to that of Global, particularly at larger sample sizes. But given the substantial size inflation observed for Generator in several settings, its empirical power curves should be interpreted with caution.

Next we consider another three settings where $X,Y$ still reside in metric spaces but $Z\in\mathbb R$ so that we can additionally include the profile association test (PA) of \citet{ZhouMuller2026} for comparison. Setting 4 is constructed by geodesic interpolation in the SPD space, as in \citet{ZhouMuller2026}. Setting 5 concerns distribution functions in Wasserstein space and Setting 6 uses a circle in $\mathbb R^2$.

\begin{itemize}
\item \textbf{Setting 4.} Generate $Z\sim\mathrm{Unif}(0,1)$, $T_X,T_0\sim N(0,0.35^2)$, $r_X,r_0\sim \mathrm{Unif}(0.6,1.4)$, $\Theta_X,\Theta_0\sim\mathrm{Unif}(0,2\pi)$ and $\xi\sim N(0,0.1^2)$. Define
\begin{equation*}
    H(\theta)=\left(
        \begin{array}{cc}
            \cos\theta & \sin\theta\\
            \sin\theta & -\cos\theta\\
        \end{array}
        \right),\quad B(t,r,\theta)=\exp\{tI_2+rH(\theta)\}.
\end{equation*}
Let $X_0=B(T_X,r_X,\Theta_X)$, $Y_0=B(T_0,r_0,\Theta_0)$, and construct the target matrix 
\[
P=B(T_0,r_0,\Theta_X+14.5\pi Z+\xi).
\] 
Thus the target retains $Y_0$'s scale and anisotropy magnitude while its direction depends on $X$ and $Z$. With $G(z)=\mathrm{diag}(e^{0.15(z-0.5)},e^{-0.15(z-0.5)})$, set
\begin{equation*}
X=G(Z)X_0G(Z),\quad Y=G(Z)(Y_0\#_\rho P)G(Z),
\end{equation*}
where $A\#_\rho B=A^{1/2}(A^{-1/2}BA^{-1/2})^\rho A^{1/2}$ denotes affine-invariant geodesic interpolation. Use the affine-invariant Riemannian distance for $X,Y\in\mathrm{Sym}^+(2)$ and absolute distance for $Z$. Here $\rho$ is the interpolation proportion, and the conditional shape distribution of $Y$ can change with $\rho$.

\item \textbf{Setting 5.} Generate $Z\sim \mathrm{Unif}(0,1)$ and $U,E\sim \mathrm{Unif}(-1,1)$. Define 
\[
\mu_X=0.5Z+U, \quad \mu_Y=0.5Z+\rho[\sin\{\pi\mu_X+11.25\pi Z\}+0.22U]+0.6E. 
\]
The observations are the complete Gaussian distributions $X=N(\mu_X,1)$, $Y=N(\mu_Y,1)$, together with the scalar $Z$. Equip $X$ and $Y$ with 2-Wasserstein distance. Since their variances are fixed, $W_2\{N(\mu,1),N(\mu',1)\}=|\mu-\mu'|$. Use absolute distance for $Z$. The sinusoidal term has a phase that changes with $Z$, while the linear term supplies an additional dependence component. Here $\rho$ controls signal amplitude, and the conditional marginal distribution of $Y$ can vary with $\rho$.

\item \textbf{Setting 6.} Generate $Z\sim \mathrm{Unif}(0,1)$, $U\sim\mathrm{Unif}(-\pi,\pi)$, $V\sim \mathrm{Unif}(0,1)$. For $0\leq \rho<1$, define wrapped Cauchy angular noise by 
\[
E_\rho=2\arctan\left[\frac{1-\rho}{1+\rho}\tan\Big\{\pi\big(V-\frac{1}{2}\big)\Big\}\right].
\]
Set $\phi(Z)=12.125\pi Z+0.175\sin(12.125\pi Z)$ and $\Psi=U+\phi(Z)+E_\rho$. Define
\[
\theta_X=U+0.3\sin(U)+2\pi Z,\quad \theta_Y=\Psi+0.3\sin(\Psi)+2\pi Z,
\]
and $X=(\cos\theta_X,\sin\theta_X)$, $Y=(\cos\theta_Y,\sin\theta_Y)$.
Use shortest-arc geodesic distance on $\mathbb S^1$ for $X$ and $Y$: $d_{\mathbb S^1}\{x(\theta),x(\theta')\}=\arccos\{\cos(\theta-\theta')\}$, and absolute distance for $Z$. At $\rho=0$, the angular noise is uniform and yields conditional independence. Increasing $\rho$ changes the conditional dependence while preserving both conditional marginals. In the implementation, $\phi$ is set to zero at $\rho=0$; this produces exactly the same null distribution. Intuitively, we draw a uniform angle $U$ as the starting direction for $X$. The starting direction for $Y$ is obtained by adding a $Z$-dependent phase and wrapped Cauchy angular noise to $U$. At $\rho=0$, the noise is uniform around the circle, completely removing the connection between the two directions. As $\rho$ increases, the noise becomes more concentrated around zero, so the angular relationship becomes more pronounced. Finally, we apply the same one-to-one angular deformation $w(t)=t+0.3\sin t$ to both $X$ and $Y$, followed by a rotation of $2\pi Z$. This deformation makes the angular distributions nonuniform while preserving conditional dependence. These transformations make the conditional marginal distributions vary with $Z$, while changing $\rho$ affects only their joint dependence.
\end{itemize}

\begin{figure}
      \centering
      \includegraphics[width=0.84\textwidth]{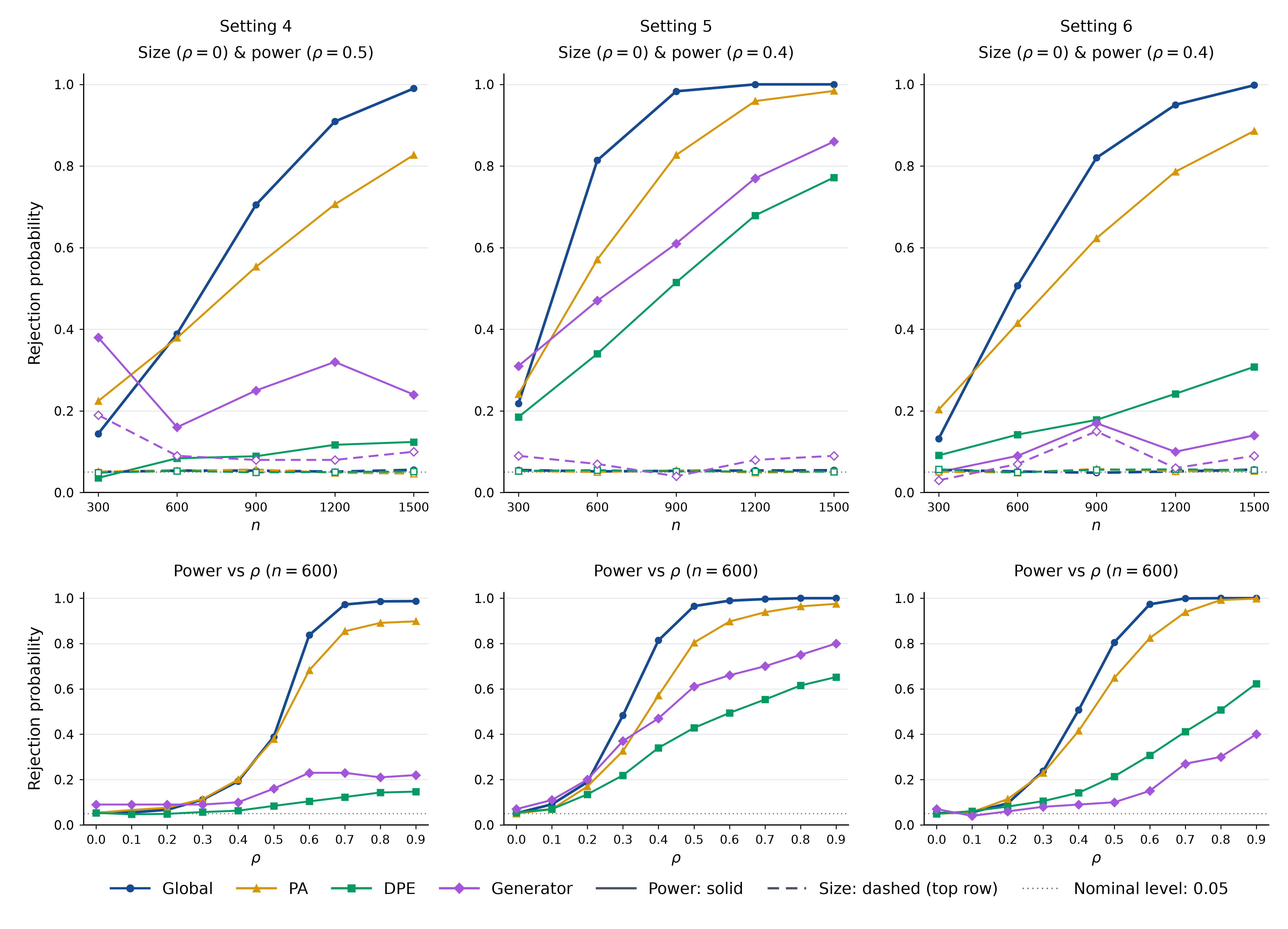}
      \caption{Empirical size and power in Settings 4--6. The upper panels vary $n$ at the null and at the indicated alternative. The lower panels show power as $\rho$ varies at $n=600$.}
      \label{simu_46}
\end{figure}

Results are presented in Figure~\ref{simu_46}. Across Settings 4–6, all methods except Generator have empirical sizes close to the nominal 5\% level, ranging from 4.6\% to 5.8\%. At the fixed alternatives shown in the upper panels, our global test gains power rapidly as the sample size increases. Although PA has higher power at \(n=300\), Global overtakes it as \(n\) grows and achieves nearly unit power at \(n=1500\) in all three settings. With \(n=600\), the lower panels show that its advantage over PA is most evident at moderate signal strengths, while DPE and Generator generally exhibits substantially lower power, particularly in Settings 4 and 6. For example, in Setting 6 with \(\rho=0.5\), the proposed method achieves 80.5\% power, compared with 64.8\% for PA, 21.4\% for DPE and 10.0\% for Generator. In this setting, changing $\rho$ preserves both conditional marginal distributions, so the signal comes entirely from the relationship between the two angles. The phase shift varies with $Z$, but observations with similar $Z$-values have similar shifts. The global statistic aggregates products of scores from nearby conditioning values, where the same pair of arcs can exhibit dependence even if the phase shift differs elsewhere.

\section{Real data applications}\label{real}
\subsection{Flower photographs}
\begin{figure}
      \includegraphics[width=1\textwidth]{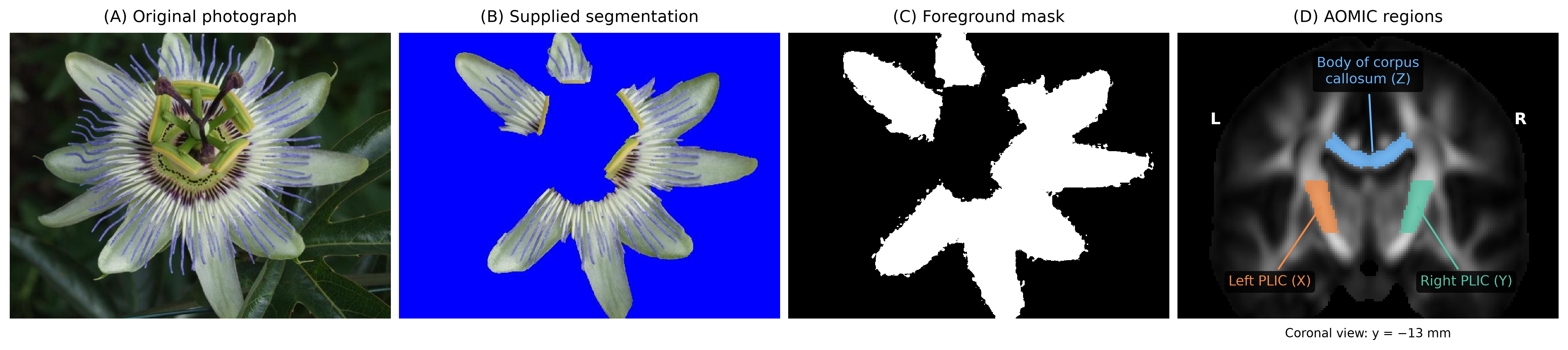}
      \caption{Illustration of the data used in the Oxford Flowers 102 and AOMIC ID1000 analyses. (A) Original flower photograph. (B) Supplied automatic segmentation, with excluded pixels shown in blue. (C) Derived binary mask, with retained foreground pixels shown in white. Colors are extracted from the original photographs at the white-mask locations. (D) A coronal view of the three white-matter regions used in AOMIC. }
      \label{flower}
\end{figure}

The Oxford Flowers 102 dataset \citep{NilsbackZisserman2008,Nilsback2009} contains 8189 color photographs from 102 flower categories. For each photograph used in the analysis, we used the supplied category label and automatic segmentation of the foreground. Figure~\ref{flower} illustrates how these files were used to construct our observations. Panel A shows the original photograph, while Panel B shows the supplied segmentation, in which the excluded area is painted blue. We converted this segmentation into the binary mask in Panel C, where white pixels indicate the foreground retained for analysis.

Each image produced three variables. The first, $X$, describes which colors occur and in what proportions. We collected the original RGB values at the white-mask locations and divided each color channel into eight intervals, producing $8^3=512$ color bins. The proportion of retained pixels in each bin forms a probability vector whose entries sum to one. Thus, $X$ summarizes color composition without retaining the locations of individual colors. The second variable, $Y$, is the supplied flower-category label.

The third variable, $Z$, describes how the retained foreground is spread across the image. We recorded the horizontal and vertical coordinates of the white pixels in Panel C, scaled both coordinates by the image's longer side, and calculated their $2\times 2$ covariance matrix. Its diagonal entries describe horizontal and vertical spread, while its off-diagonal entry reflects their joint orientation. This matrix is a coarse spatial summary; it does not encode the complete flower outline. Consequently, each observation consists of a color distribution $X$, a category $Y$, and a spatial covariance matrix $Z$.

After checks for insufficient foreground, duplicates, and gross segmentation failures, 7920 images remained eligible. We randomly selected 2000 images, covering all 102 categories. We ask whether color composition provides information about flower category beyond the foreground's coarse spatial distribution. We used Fisher--Rao distance for color distributions, discrete distance for categories, and the affine-invariant Riemannian metric for SPD matrices.

Color profiles used 64 centers and nine radii per center; category profiles used single-category events. The neighborhood size $k$ was selected separately for each training block by internal three-fold cross-validation using Brier loss. A single pairing radius $h$, controlling proximity in $Z$, was selected by outer cross-validation using predictive log loss. We considered 200 neighborhood fractions from 0.005 to 1 for $k$ and 105 distance-quantile candidates for $h$. The selected values were $k=(434,267,274)$ for the three folds, respectively, and $h=1.3632$. After selecting these values, we used 4999 observation-level Gaussian multiplier replicates. The observed global statistic was $Q_n=9.550\times 10^{-6}$, and no replicate reached it. The plus-one bootstrap calculation therefore gave $p=0.0002$, the smallest reportable value with 4999 replicates. The test rejected conditional independence, suggesting that flowers with similar overall foreground spread can still differ systematically in color composition across categories. Color therefore provides information that is not captured by this geometric summary, motivating its inclusion in flower-recognition models.

\subsection{Diffusion tensors from MRI}
This example examines three white-matter regions: the left and right posterior limbs of the internal capsule (PLIC) and the body of the corpus callosum. The two PLIC regions occupy corresponding deep locations in the left and right cerebral hemispheres, between the thalamus and lentiform nucleus. They contain major pathways carrying motor and sensory signals between the cerebral cortex and other parts of the nervous system. The corpus callosum connects the two cerebral hemispheres; its body is the middle portion of this bundle, near the brain's midline and above the PLIC regions. Figure~\ref{flower}(D) shows their locations. These anatomical roles motivate an exploratory study of how measurements from the three regions vary together across participants. 

The ID1000 dataset from the Amsterdam Open MRI Collection (AOMIC) contains MRI data from 928 participants \citep{SnoekEtAl2021}. We used its publicly released diffusion-tensor derivatives. Diffusion MRI measures the movement of water within tissue. At each voxel, the diffusion tensor is a symmetric $3\times3$ matrix describing the magnitude and principal directions of water diffusion \citep{BasserEtAl1994}. A participant therefore contributes a field of matrices in three-dimensional space. We summarized the matrices within each selected brain region by their Fr\'echet mean under the affine-invariant metric \citep{PennecFillardAyache2006}. This produces one SPD matrix for each region: $X$ for the left PLIC, $Y$ for the right PLIC, and $Z$ for the corpus callosum body. The affine-invariant metric was used for all three variables. After checks for tensor validity and brain-region alignment, 856 participants remained. Each participant, rather than each voxel, contributes one observation. We ask whether the left and right PLIC tensor summaries are conditionally independent given the callosal-body tensor summary. 

As in the flower analysis, we selected 64 profile centers and nine radii per center. Internal three-fold Brier-loss cross-validation chose $k$ from 200 neighborhood fractions, and outer predictive-log-loss cross-validation selected a common pairing radius $h$ from 105 distance-quantile candidates. The selected values were $k=(23,38,26)$ for the three folds, respectively, and $h=0.18543$. The observed global statistic was $Q_n=7.380\times 10^{-5}$, and none of the 4999 Gaussian multiplier replicates reached this value, giving $p=0.0002$ at the Monte Carlo reporting floor. The test rejected conditional independence, indicating an association between the bilateral PLIC tensors after conditioning on the callosal-body tensor, which is biologically plausible because the left and right PLICs are homologous regions containing major sensorimotor pathways. Previous diffusion MRI studies \citep{WahlEtAl2010} have reported correlated variation across homologous white-matter tracts. Our analysis indicates that a single measurement of callosal tissue does not capture all the satistical dependence between the two PLIC regions. One possible explanation is that shared developmental or genetic influences contribute to tissue organization on both sides \citep{ChiangEtAl2009}.

\section{Discussion}
\label{sec:discussion}
The two tests use the same residual scores to detect dependence spread across the conditioning space or concentrated in a particular region. In the numerical analyses, the same observations are used to choose the ball centers and radii, and to compute the global statistic. Establishing when multiplier calibration controls size under this reuse of the data would extend the current theory, which assumes independently sampled pairs of balls and prescribed tuning sequences. A related question is whether a global test that combines several pairing radii can adapt to unknown smoothness and local dimension, and how its detection rate compares with the rate available when these quantities are known.

\bibliographystyle{abbrvnat}
\begingroup
\hypersetup{urlcolor=black}
\bibliography{mainbib}
\endgroup

\end{document}